\documentclass[fleqn,usenatbib]{mnras}

\usepackage[T1]{fontenc}
\usepackage{newtxtext,newtxmath}
\usepackage{amsmath}
\usepackage{mathtools}
\usepackage{graphicx}
\usepackage{booktabs}
\usepackage{catchfile}
\usepackage[table,dvipsnames]{xcolor}
\usepackage{array}
\usepackage{tabularx}
\usepackage{enumitem}
\usepackage{bm}
\usepackage{caption}
\usepackage{url}
\usepackage{microtype}
\usepackage{hyperref}
\usepackage{placeins}
\usepackage{float}
\usepackage{capt-of}
\setlist[itemize]{nosep, topsep=2pt, partopsep=0pt, labelindent=0pt, labelsep=0.5em, leftmargin=*, label=\textbullet}
\hypersetup{hypertexnames=false,colorlinks=true,citecolor=blue,linkcolor=blue,urlcolor=blue}

\newcommand{\MESSRawSBtwoConfirmedN}{515}
\newcommand{\MESSRawSBtwoDowngradedN}{455}
\newcommand{\MESSUpgradedTotalN}{722}

\makeatletter
\def\fps@table{t}
\makeatother

\newcommand{\MESS}{\textit{MESS}}
\newcommand{\TODCOR}{\textit{TODCOR}}
\newcommand{\NFM}{\citetalias{Nachmani2026MESSI}}
\defcitealias{Nachmani2026MESSI}{NFM26}
\newcommand{\Sone}{\ensuremath{\mathrm{S1}}}
\newcommand{\SBone}{\ensuremath{\mathrm{SB1}}}
\newcommand{\SBtwo}{\ensuremath{\mathrm{SB2}}}
\newcommand{\kms}{\ensuremath{\mathrm{km\,s^{-1}}}}

\newcommand{\vsini}{\ensuremath{\mathrm{v}\sin i}}
\newcommand{\Ktwentyfour}{\ensuremath{\mathrm{K24}}}
\newcolumntype{L}[1]{>{\raggedright\arraybackslash}p{#1}}
\newcolumntype{Y}{>{\centering\arraybackslash}X}
\definecolor{catalogrule}{gray}{0.70}
\newcommand{\catalogvrulewidth}{0.20pt}
\newcolumntype{V}{!{\color{catalogrule}\vrule width \catalogvrulewidth}}
\newcommand{\catalogtablesize}{\scriptsize}

\newcommand{\MESSFinalSBtwoN}{1237}

\newcommand{\MESSRetainedEpochN}{20\,656}
\newcommand{\MESSEpochRetentionFraction}{95.4}

\newcommand{\MESSKtwentyfourWorkingNotFinalN}{115}

\newcommand{\MESSCornerAlphaOmittedN}{6}

\newcommand{\MESSGaiaExactSBoneN}{61}

\IfFileExists{MESS_filtering_counts.tex}{%
  \newcommand{\MESSParentSystemsN}{46\,592}%
\newcommand{\MESSParentLegitimateSpectraN}{757\,984}%
\newcommand{\MESSParentMinEpochsN}{10}%
\newcommand{\MESSParentMaxEpochsN}{59}%
\newcommand{\MESSCAVEAnalyzedSpectraN}{822\,398}%
\newcommand{\MESSCAVERemovedSpectraN}{53\,657}%
\newcommand{\MESSCAVERetainedSpectraN}{768\,741}%
\newcommand{\MESSCAVESystemsAfterTenN}{44\,547}%
\newcommand{\MESSCAVESystemsRemovedN}{2045}%
\newcommand{\MESSSNRAnalyzedSpectraN}{751\,499}%
\newcommand{\MESSSNRRemovedSpectraN}{33\,536}%
\newcommand{\MESSSNRRetainedSpectraN}{717\,963}%
\newcommand{\MESSSNRSystemsAfterTenN}{42\,946}%
\newcommand{\MESSSNRSystemsRemovedN}{1601}%
\newcommand{\MESSRVInvalidSystemsN}{2}%
\newcommand{\MESSRVSystemsEvaluatedN}{42\,944}%
\newcommand{\MESSRVBoundaryRemovedSystemsN}{28\,075}%
\newcommand{\MESSWorkingSystemsN}{14\,869}%
}{%
  \newcommand{\MESSParentSystemsN}{46\,592}%
  \newcommand{\MESSParentLegitimateSpectraN}{757\,984}%
  \newcommand{\MESSParentMinEpochsN}{10}%
  \newcommand{\MESSParentMaxEpochsN}{59}%
  \newcommand{\MESSCAVEAnalyzedSpectraN}{822\,398}%
  \newcommand{\MESSCAVERemovedSpectraN}{53\,657}%
  \newcommand{\MESSCAVERetainedSpectraN}{768\,741}%
  \newcommand{\MESSCAVESystemsAfterTenN}{44\,547}%
  \newcommand{\MESSCAVESystemsRemovedN}{2045}%
  \newcommand{\MESSSNRAnalyzedSpectraN}{751\,499}%
  \newcommand{\MESSSNRRemovedSpectraN}{33\,536}%
  \newcommand{\MESSSNRRetainedSpectraN}{717\,963}%
  \newcommand{\MESSSNRSystemsAfterTenN}{42\,946}%
  \newcommand{\MESSSNRSystemsRemovedN}{1601}%
  \newcommand{\MESSRVInvalidSystemsN}{2}%
  \newcommand{\MESSRVSystemsEvaluatedN}{42\,944}%
  \newcommand{\MESSRVBoundaryRemovedSystemsN}{28\,075}%
  \newcommand{\MESSWorkingSystemsN}{14\,869}%
}

\IfFileExists{MESS_external_classification_counts.tex}{%
}{%
}

\IfFileExists{MESS_gaia_class_rows_v20.tex}{%
  \newcommand{\MESSGaiaClassRows}{
\multicolumn{1}{c}{No external class} & \multicolumn{1}{c}{1072} & \multicolumn{1}{c}{86.7} \\
\multicolumn{1}{c}{\texttt{SB1}} & \multicolumn{1}{c}{61} & \multicolumn{1}{c}{4.9} \\
\multicolumn{1}{c}{\texttt{EB}} & \multicolumn{1}{c}{56} & \multicolumn{1}{c}{4.5} \\
\multicolumn{1}{c}{\texttt{ASO}} & \multicolumn{1}{c}{19} & \multicolumn{1}{c}{1.5} \\
\multicolumn{1}{c}{\texttt{SB2}} & \multicolumn{1}{c}{13} & \multicolumn{1}{c}{1.1} \\
\multicolumn{1}{c}{\texttt{ASO/SB1}} & \multicolumn{1}{c}{7} & \multicolumn{1}{c}{0.6} \\
\multicolumn{1}{c}{\texttt{AS1}} & \multicolumn{1}{c}{4} & \multicolumn{1}{c}{0.3} \\
\multicolumn{1}{c}{\texttt{SB1/EB}} & \multicolumn{1}{c}{3} & \multicolumn{1}{c}{0.2} \\
\multicolumn{1}{c}{\texttt{ASO/SB2}} & \multicolumn{1}{c}{1} & \multicolumn{1}{c}{0.1} \\
\multicolumn{1}{c}{\texttt{ASO/EB}} & \multicolumn{1}{c}{1} & \multicolumn{1}{c}{0.1} \\
}%
}{%
  \newcommand{\MESSGaiaClassRows}{%
  No external class & 1072 & 86.7 \\
  \texttt{SB1} & 61 & 4.9 \\
  \texttt{EB} & 56 & 4.5 \\
  \texttt{ASO} & 19 & 1.5 \\
  \texttt{SB2} & 13 & 1.1 \\
  \texttt{ASO/SB1} & 7 & 0.6 \\
  \texttt{AS1} & 4 & 0.3 \\
  \texttt{SB1/EB} & 3 & 0.2 \\
  \texttt{ASO/SB2} & 1 & 0.1 \\
  \texttt{ASO/EB} & 1 & 0.1 \\}%
}
\IfFileExists{MESS_tess_class_rows_v20.tex}{%
  \newcommand{\MESSTessClassRows}{
\multicolumn{1}{c}{No external class} & \multicolumn{1}{c}{1058} & \multicolumn{1}{c}{85.5} \\
\multicolumn{1}{c}{\texttt{ROT}} & \multicolumn{1}{c}{176} & \multicolumn{1}{c}{14.2} \\
\multicolumn{1}{c}{\texttt{EB}} & \multicolumn{1}{c}{2} & \multicolumn{1}{c}{0.2} \\
\multicolumn{1}{c}{\texttt{EB/ROT}} & \multicolumn{1}{c}{1} & \multicolumn{1}{c}{0.1} \\
}%
}{%
  \newcommand{\MESSTessClassRows}{%
  No external class & 1058 & 85.5 \\
  \texttt{ROT} & 176 & 14.2 \\
  \texttt{EB} & 2 & 0.2 \\
  \texttt{EB/ROT} & 1 & 0.1 \\}%
}

\title[\MESS{} LAMOST DR11 SB2 catalogue]{\MESS{}--LAMOST. I. Mass and flux ratios for 1237 double-lined spectroscopic binaries from {LAMOST} {DR11}}

\author[G. Nachmani, T. Mazeh and S. Faigler]{%
Gil Nachmani\thanks{E-mail: gilnachmani@mail.tau.ac.il},
Tsevi Mazeh and Simchon Faigler\\
School of Physics and Astronomy, Faculty of Exact Sciences, Tel Aviv University, Tel Aviv 69978, Israel
}

\begin{document}
\maketitle

\begin{abstract}
The Multi-Epoch Spectroscopic Solver (\MESS{}) fits all spectra of a
double-lined spectroscopic binary (\SBtwo{}) candidate with a single pair of
stellar templates and one flux-ratio coefficient, $\alpha$, to derive the radial
velocities (RVs) of the two components of each spectrum.
Since the two stars orbit their common centre of mass, the secondary
RVs of a genuine \SBtwo{}, plotted against the primary RVs, fall on a straight
line, the Wilson line, whose slope gives the mass ratio, $q$, independently of
the orbital period and phase.
\MESS{} therefore classifies an object as an \SBtwo{} according to the significance of its Wilson-line fit.
Here we apply \MESS{} to the medium-resolution {LAMOST} {DR11} red-arm
spectra. After removing spectra that correlate poorly with the
other spectra of the same target or have a low signal-to-noise ratio, and
keeping only systems with significant RV variability and at least 10 spectra, we obtain
\MESSWorkingSystemsN{} well-sampled multi-epoch systems, among which we
identify \MESSFinalSBtwoN{} \SBtwo{} systems. For these systems, we release both component velocities at every epoch used in the final Wilson fit, together with each system's $q$, $\alpha$, systemic velocity
and the fitted stellar parameters of the two templates.
The $\alpha$--$q$ plane separates into two distinct branches, of which only the
lower one follows the trend expected for main-sequence pairs; on the
upper one, the secondaries are brighter than main-sequence stars of the same
mass, as expected in contact binaries and Algol-type systems.
\end{abstract}


\section{Introduction}
\label{sec:introduction}

Binary and multiple stars are central to stellar astrophysics. How many of
them there are, and how they are distributed in period, eccentricity,
separation and mass ratio, record how they formed and what has happened to
them since \citep{Bate2012,DucheneKraus2013,MoeDiStefano2017}. Companions are
common among nearby solar-type stars \citep{DuquennoyMayor1991,Raghavan2010},
and among massive stars they are even more common and more likely to interact
\citep{Sana2012}. Those interactions matter, because a star with a close
companion can end its life quite differently from one without.

Single-lined spectroscopic binaries (\SBone{} systems) show only one set of stellar absorption lines, usually because the companion
is faint.
Repeated changes in the radial velocity (RV) of the visible star reveal its motion around the unseen companion. If the observations cover the orbit, they can determine the period, eccentricity and RV semi-amplitude, and hence the spectroscopic mass function, which constrains the companion mass but still depends on the unknown orbital inclination. An \SBone{} orbit therefore does not by itself give a unique mass ratio; additional information, such as eclipses or astrometry, is required \citep{Pourbaix2004,Gosset2025GaiaSpectro}.

Double-lined spectroscopic binaries (\SBtwo{} systems) show absorption lines from both stars, but they can be difficult to identify reliably. The secondary may contribute only a small fraction of the observed light, the two line patterns overlap when their RVs are similar, and rapid rotation or low signal-to-noise ratio (SNR) can make the lines broad or weak. Sparse observations may also miss the orbital phases at which the two line patterns are most clearly separated. Once both RV sequences have been measured, however, they follow the linear
Wilson relation, whose slope gives the mass ratio ($q=M_2/M_1$) without
requiring the orbital period or a complete orbital fit \citep{Wilson1941}.
Figure~\ref{fig:mess_examples} illustrates what this looks like in practice
for nine systems of the present catalogue: each epoch contributes one point in
the plane of the two component velocities, and in a genuine \SBtwo{} the
points of a system fall along a single straight line whose slope is $-1/q$.  When eclipsing, astrometric or resolved-imaging observations are also available, these systems can provide the individual stellar masses and, for eclipsing systems, the stellar radii \citep{Torres2010}. Systems with such measurements provide benchmark tests of stellar-evolution models.
Large \SBtwo{} catalogues analysed in a uniform way also supply measured mass
ratios for studies of binary populations, so long as the selection effects of
the survey are accounted for
\citep{Pourbaix2004,Goldberg2003,Shahaf2017,ShahafMazeh2019}.

Spectroscopic surveys now make it possible to search for \SBtwo{} systems among millions of stars. The Large Sky Area Multi-Object Fiber Spectroscopic Telescope \citep[LAMOST;][]{Cui2012,Zhao2012}, {APOGEE} \citep{Majewski2017}, {Gaia} Radial Velocity Spectrometer \citep[RVS;][]{Katz2023,GaiaCollaboration2023DR3}, {GALAH} \citep{DeSilva2015} and the {Gaia--ESO} Survey \citep{Randich2022} provide large spectroscopic data sets, often with more than one observation of the same star. {LAMOST}'s Medium-Resolution Survey ({LAMOST}-MRS) records spectra of many stars in a single exposure and revisits selected fields over time. It has a resolving power of $R\simeq7500$ and records two wavelength ranges
separately: a blue arm covering 4950--5350~\AA{} and a red arm covering
6300--6800~\AA{} \citep{Liu2020MRS,Li2023MRSB,LAMOSTDR11MRDoc}.  The goal of this work is to identify \SBtwo{} systems in the {LAMOST} data.

Reliable \SBtwo{} identification
is difficult when the observations are sparse, the SNR varies between observations, the two line patterns overlap, the continuum shape changes, or small instrumental RV offsets vary with time \citep{Wang2019RV,Zhang2021RVStandards}.

Most automated RV analyses begin with a one-dimensional cross-correlation function \citep[CCF;][]{TonryDavis1979}. Composite-spectrum methods include broadening functions \citep{Rucinski1992}, least-squares deconvolution \citep{Donati1997}, likelihood-based template matching \citep{AngladaEscudeButler2012}, spectral disentangling \citep{SimonSturm1994,Hadrava1995,GonzalezLevato2006,Ilijic2004}, direct binary spectral modelling \citep{ElBadryRix2018,Kovalev2022,Kovalev2024catalog}, and the two-dimensional correlation method \TODCOR{} \citep{ZuckerMazeh1994}. We use \TODCOR{} because it fits two templates and velocities simultaneously, which is equivalent to a maximum-likelihood analysis \citep{Zucker03}, rather than requiring an isolated secondary CCF peak.

For an \SBtwo{}, the points in the plane of the primary and secondary RVs follow a line whose slope and intercept determine the mass ratio and systemic velocity \citep{Wilson1941}. This is especially useful when a star has been observed only a
few times, at irregular intervals: the line needs the two
velocities of each observation, and nothing else. How well the velocity pairs follow that line therefore provides evidence
that does not depend on the period, and it can separate a real two-component
system from one that a spectral model merely prefers. Hierarchical systems, chance alignments within the fibre aperture, scattered moonlight or other solar-spectrum contamination, or incomplete velocity-plane coverage can nevertheless mimic or distort this relation \citep{Kovalev2024False,Wang2025Moonlight}. Reliable survey catalogues therefore require two-template fitting, model comparison, epoch-level quality control and explicit validation diagnostics.

In \citet*[][hereafter \NFM{}]{Nachmani2026MESSI}, we introduced \MESS{}, the Multi-Epoch Spectroscopic Solver. \MESS{} fits all usable spectra of a target together, using a theoretical library of templates.
Here we apply \MESS{} to {LAMOST} {DR11} using an {ATLAS9}/{BOSZ} atmospheric library,
instead of the {PHOENIX}
templates used in \NFM{}. The algorithm can use either library;
Section~\ref{sec:templates} describes our comparison and the motivation
for this choice.

\MESS{} compares three models: a star with one constant RV (\Sone{}), a system with one visible spectrum whose RV changes between observations (\SBone{}), and a system in which both stellar spectra and both RVs are measured in each observation (\SBtwo{}). For the \SBtwo{} model, \MESS{} extends \TODCOR{} by selecting one pair of stellar templates jointly from all observations while measuring two RVs at every epoch. The period-independent Wilson relation then gives the mass ratio and systemic velocity. \NFM{} tested the method on 1500 simulated {LAMOST}-MRS systems at
$\mathrm{SNR}=50$, and recovered the correct
\Sone{}/\SBone{}/\SBtwo{} class about 95 per cent of the time.

Of the three models, the one that fits best after allowing for its number of
free parameters gives an initial classification, but only an initial one: the
final decision rests on the measured velocities, and it often disagrees with
that first choice.
Our priority throughout is a catalogue of reliable identifications,
rather than a longer list of less certain candidates. The
result is \MESSFinalSBtwoN{} \SBtwo{} systems, with the velocities of both
components measured at \MESSRetainedEpochN{} epochs.
We release the individual-epoch
velocities and the Wilson diagnostics so that both the measurements and the
classifications can be checked and used in later orbital work.

We use the red arm alone, for the following reason. The two MRS arms are delivered as separate products and are not placed on a common flux scale \citep{LAMOSTDR11MRDoc,LAMOSTDR11FAQ}. Our model describes the light of the secondary relative to the primary with a single coefficient, but two stars of different colours do not have the same brightness ratio in the blue and in the red. Fitting both arms together would therefore require either one coefficient per arm or a coefficient that changes with wavelength, and either choice would mix the colours of the two stars with the different normalization and weighting of the two data sets. We therefore use the red arm alone, so that the fitted templates and the fitted flux ratio always refer to one clearly defined wavelength range.

Section~\ref{sec:data_preparation} describes the {LAMOST} data preparation, Section~\ref{sec:raw_mess} presents the \MESS{} analysis and the identified \SBtwo{} sample, and Section~\ref{sec:sb2_catalog} presents the \SBtwo{} catalogue products.
Section~\ref{sec:external_methods}
cross-matches our catalogue with classifications from Gaia and the Transiting Exoplanet Survey Satellite (TESS), and
Section~\ref{sec:k24_comparison} compares our mass
ratios with those of
\citet[][hereafter \Ktwentyfour{}]{Kovalev2024catalog},
\citet{Guo2025LAMOSTOrbits}, and Gaia DR3.
Section~\ref{sec:giant_candidates} examines the luminous giant
candidates, followed by a discussion in Section~\ref{sec:discussion}.

\section{Data preparation
}
\label{sec:data_preparation}

This section outlines the preprocessing of the {LAMOST} data. Section~\ref{sec:mrs_data} presents the {LAMOST}-MRS multi-epoch data set, Section~\ref{sec:selection} lists the selection stages, and Section~\ref{sec:cleaning} describes the normalization, resampling and cleaning of individual spectra. Appendix~\ref{app:selection_equations} gives the exact equations behind the selection and the follow-up analysis.

\subsection{The {LAMOST}-MRS multi-epoch data set}
\label{sec:mrs_data}

{LAMOST}-MRS feeds 4000 fibres spread over a field of view of about
20~deg$^2$, so a single exposure records up to 4000 spectra
\citep{Cui2012,Zhao2012,Liu2020MRS}.
Through its multi-epoch strategy, the survey revisits fields on many nights, yielding repeated observations for 679\,578 targets in the {LAMOST} MRS Multiple Epoch Catalog of {DR11} \citep{LAMOSTDR11MRDoc}.\footnote{\url{https://www.lamost.org/dr11/v1.1/catalogue}} For every observation the survey provides a spectrum co-added from its individual exposures, with the corresponding SNR, and RV estimates for each exposure separately. In most cases, the {LAMOST} analysis also
provides effective temperature, surface gravity and
metallicity estimates derived from the co-added spectrum.

\subsection{Selecting the systems to analyse}
\label{sec:selection}

Of the 679\,578 targets, we focus only on the ones with at least
\MESSParentMinEpochsN{} observations carrying a {LAMOST} effective-temperature
estimate. The temperature requirement defines the parent sample, but the
screening below is applied to every red-arm spectrum of a parent target,
including those without a temperature estimate.
The parent sample contains \MESSParentSystemsN{} targets with
\MESSParentMinEpochsN{}--\MESSParentMaxEpochsN{} epochs carrying a {LAMOST} temperature estimate, totalling
\MESSParentLegitimateSpectraN{} such epochs out of
\MESSCAVEAnalyzedSpectraN{} red-arm spectra for these targets.

Three successive criteria reduce this sample to the targets that enter the
\MESS{} analysis; two are applied at the individual-spectrum level, and the third at the target level:

\begin{itemize}
\item \textbf{Spectrum agreement:}
This criterion removes spectra that are inconsistent with the other spectra of the same target (see details in Appendix~\ref{app:preselection_equations}).
Of the \MESSCAVEAnalyzedSpectraN{} spectra examined,
\MESSCAVERemovedSpectraN{} were removed, leaving \MESSCAVERetainedSpectraN{}.
Requiring at least \MESSParentMinEpochsN{} remaining epochs then removed
\MESSCAVESystemsRemovedN{} targets, leaving \MESSCAVESystemsAfterTenN{}.

\item \textbf{SNR:}
This quality cut requires each accepted observation to have
a red-arm $\mathrm{SNR}\geq20$.
Of the \MESSSNRAnalyzedSpectraN{} spectra from the
surviving targets, \MESSSNRRemovedSpectraN{} were removed, leaving
\MESSSNRRetainedSpectraN{}. Requiring at least
\MESSParentMinEpochsN{} remaining epochs then removed \MESSSNRSystemsRemovedN{}
targets, leaving \MESSSNRSystemsAfterTenN{}.

\item \textbf{RV variability:} This criterion keeps targets with significant RV variability. For each target, we compute a robust scatter of the {LAMOST} red-arm individual RVs and compare it with an SNR-dependent threshold that decreases with increasing median SNR (see Appendix~\ref{app:preselection_equations}).
After excluding \MESSRVInvalidSystemsN{} targets without valid {LAMOST} RVs,
the variability threshold removed \MESSRVBoundaryRemovedSystemsN{} of the
remaining \MESSRVSystemsEvaluatedN{} targets.
\end{itemize}
The \MESS{} analysis is then applied to the resulting working sample of \MESSWorkingSystemsN{} systems.

\begin{figure*}
\centering
\includegraphics[height=0.48\textwidth]{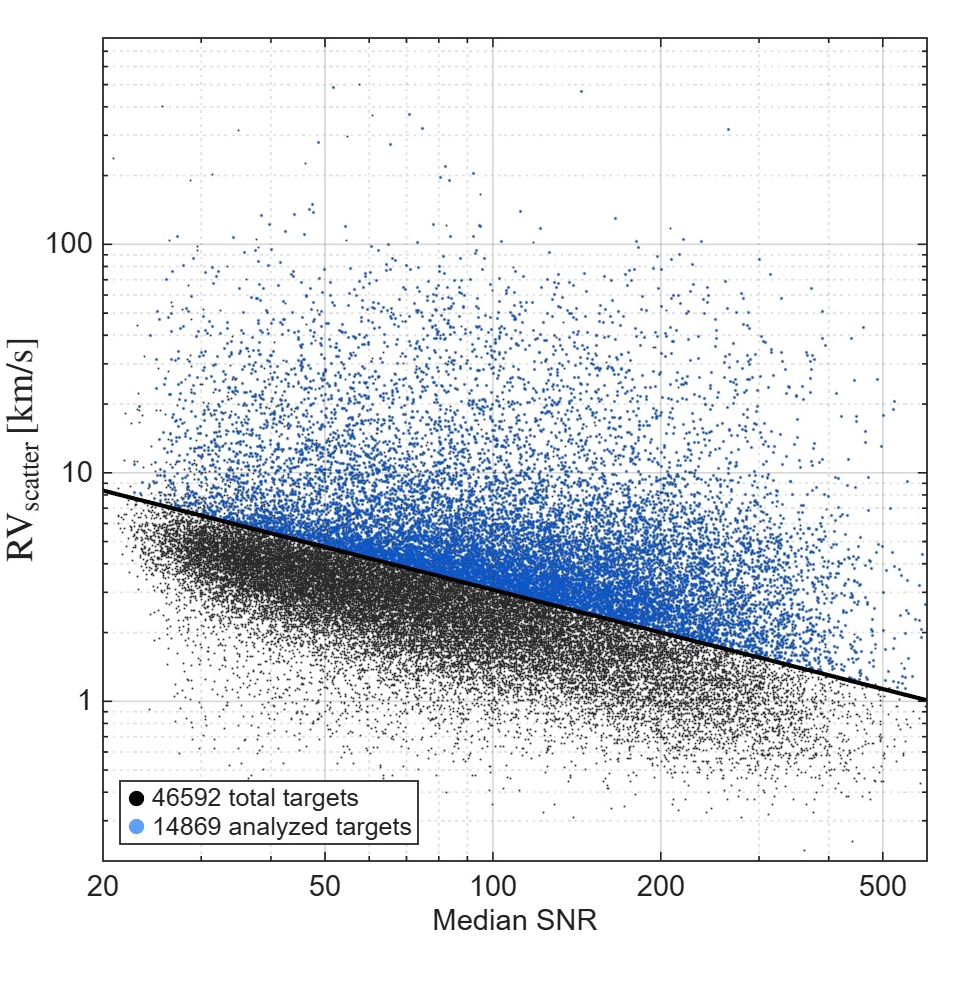}\hfill
\includegraphics[height=0.51\textwidth]{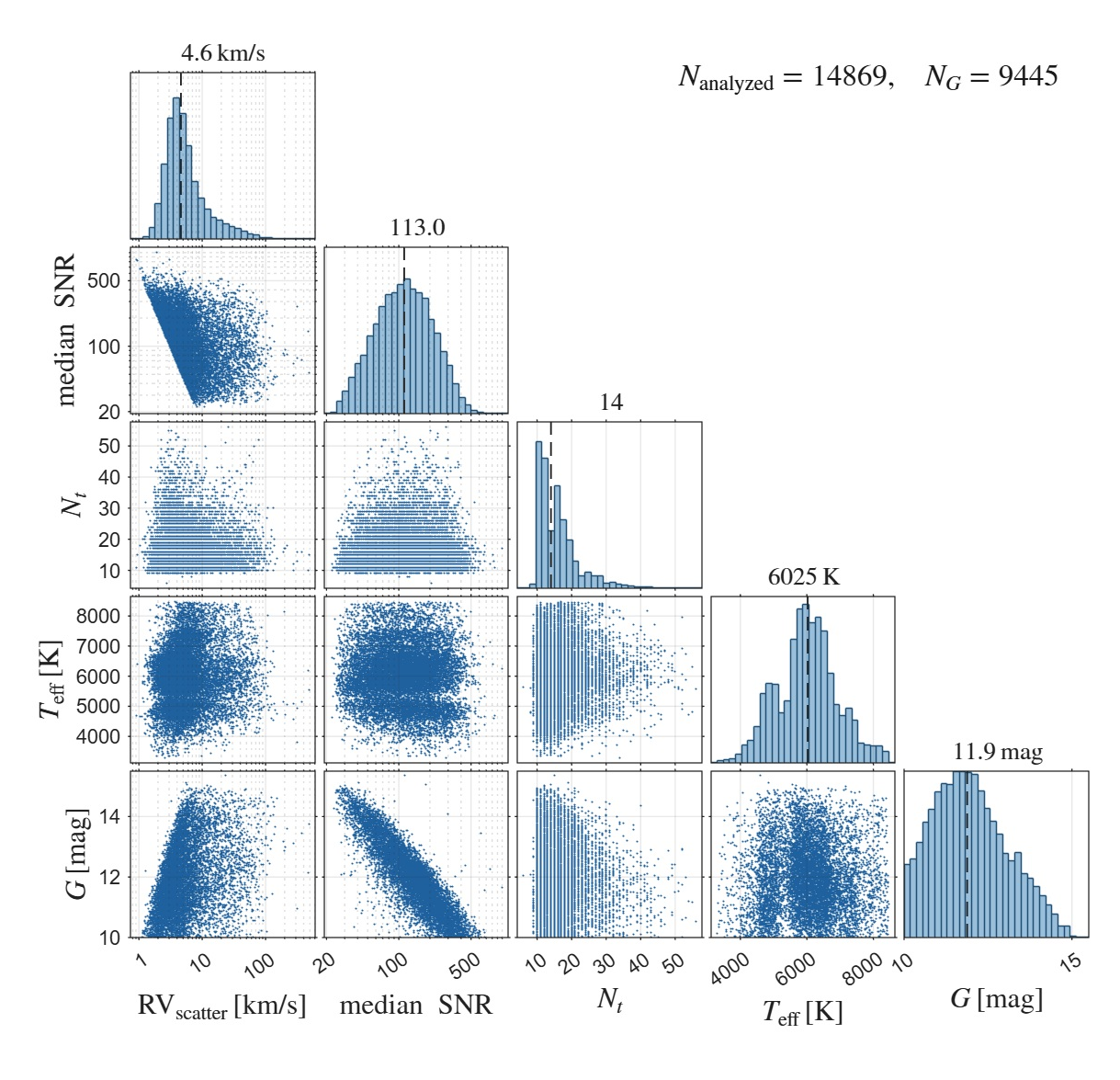}

\caption{\textbf{Selection and properties of the \MESS{} working sample.}
\emph{Left:} Robust {LAMOST} red-arm RV scatter versus median SNR for the \MESSParentSystemsN{}-target parent sample (black), the \MESSWorkingSystemsN{} selected targets (blue), and the empirical variability boundary (solid line; Appendix~\ref{app:preselection_equations}). \emph{Right:} Corner plot of RV scatter, median SNR, analysed epochs $N_t$, median {LAMOST} $T_{\rm eff}$, and Gaia $G$, with medians marked by dashed lines. Gaia $G$ is available for 9445 targets and is shown only to $G=15.5$~mag.
}

\label{fig:rv_selection}
\end{figure*}

The left panel of Figure~\ref{fig:rv_selection} shows this selection in the
median-SNR--RV-scatter plane. A dense low-scatter cloud, likely dominated by
measurement noise, is visible.
We place a simple empirical boundary along its upper edge and select the targets
above it for the \MESS{} analysis. The exact position of this line is an
arbitrary, practical choice rather than a physical division.

The right panel of Figure~\ref{fig:rv_selection} summarizes the
robust RV scatter, median red-arm SNR, number of analysed epochs $N_t$, median
{LAMOST} effective temperature $T_{\rm eff}$, and Gaia apparent $G$ magnitude
for the systems that entered the \MESS{} analysis. Gaia $G$ is available for
about two thirds of them, so the panels involving it contain fewer points.

\vspace{-5mm}

\subsection{Cleaning the spectra}
\label{sec:cleaning}

Before fitting, each red-arm spectrum is normalized and resampled onto the logarithmic wavelength grid of the templates (Section~\ref{sec:templates}). The grid spans approximately 6300--6800~\AA{} with a constant velocity
spacing of $\sim4\,\kms$ per pixel, so pixel shifts correspond directly to
velocity shifts and the $\sim40\,\kms$ instrumental resolution spans roughly
ten pixels.

Possible H$\alpha$ emission is treated as in \NFM{}:
the H$\alpha$ region is excluded from the continuum-normalization
fit, and a normalized-flux cutoff of 1.1 is applied before the
subsequent processing. This reduces the influence of emission
peaks on the template fit.

A few per cent of raw {LAMOST}-MRS spectra contain short wavelength intervals where the flux drops close to zero. These features are too narrow and deep to be stellar absorption lines and can bias the spectral fit. We therefore apply an automatic cleaning procedure to each selected red-arm spectrum, identifying affected pixels and replacing them by interpolation from nearby unaffected pixels. Accepted spectra must have finite flux in at least 90 per cent of their pixels; any remaining undefined values are replaced by the median flux of the spectrum.

As in \NFM{}, we apply no exposure-specific RV zero-point corrections of the kind derived by \citet{Zhang2021RVStandards} for {LAMOST}-MRS DR7. Using only the red arm avoids inter-arm offsets. Red-arm calibration errors can still affect the measured RVs. Section~\ref{sec:postprocessing} describes our allowance for small calibration scatter.

Three used epochs in the final catalogue appear in lists of suspected
wavelength-calibration errors compiled for \citet{Kovalev2022} and
\citet{Kovalev2024catalog} (M.~Kovalev, private communication). Nevertheless, the velocity pairs of these three epochs
agree with their systems' Wilson fit within their derived uncertainties and therefore were kept in our analysis.

\section{\MESS{} analysis and model selection}
\label{sec:raw_mess}

\subsection{ATLAS9/BOSZ template library}
\label{sec:templates}

A central part of the \MESS{} analysis is finding the best two templates to model the observed spectra.
The present analysis uses plane-parallel {ATLAS9} atmospheres \citep{CastelliKurucz2003} taken from the {BOSZ}-2017 library \citep{Bohlin2017BOSZ}.\footnote{\url{https://archive.stsci.edu/hlsp/bosz}} The library is based on a regular grid spanning 3500--10\,000~K in effective
temperature (steps of 250~K), $\log g=2.0$--5.0 (steps of 0.5~dex) and
$[\mathrm{M/H}]=-2.0$ to $0.5$ (steps of 0.25~dex). The models assume solar-scaled carbon and $\alpha$ elements and a microturbulent velocity of $2\,\kms$. We interpolate linearly inside this grid and never extrapolate beyond its boundaries.

We replaced the {PHOENIX} templates of \NFM{} with {ATLAS9}/{BOSZ}
following \citet{Bertone2004}, who found that {ATLAS9} fitted low-resolution
optical spectra of stars better than {NextGen}, an earlier generation of
{PHOENIX} models. To compare the two libraries, we fitted $192$ {LAMOST}
targets with \MESS{} using each. The two libraries gave very similar
optimized combined cross-correlation values, consistent with the agreement
that \citet{Husser2013} found between the two grids, and differed mainly in
the primary temperatures near $T_1\approx7500$~K. Finally, in tests against
real stars, \citet{Tsantaki2018} found that {ATLAS9} atmospheres, on which
{BOSZ} is based, recover the effective temperatures and metallicities of
the Gaia FGK benchmark stars, a reference set with well-determined
parameters, without systematic offsets and with small scatter.

Rotational broadening is applied with a linear limb-darkening coefficient of
0.6, a value commonly adopted in rotational-broadening analyses of optical
stellar spectra \citep[e.g.][]{Gray2005,Diaz2011Rotational}.

The original {BOSZ} spectra have a resolving power of $R_{\rm src}=20\,000$, which is higher than the {LAMOST}-MRS value of $R_{\rm tar}=7500$. We therefore convolve the templates with a Gaussian kernel of FWHM $c\sqrt{R_{\rm tar}^{-2}-R_{\rm src}^{-2}}$ to match the observational resolution.
The {BOSZ} line spectrum and theoretical continuum are smoothed separately, after which the former is divided by the latter to obtain the normalized spectrum.
The resulting template is resampled onto the 6306--6800~\AA{} vacuum-wavelength grid and normalized by the 95th percentile flux outside $6564.6\pm60$~\AA{}.

\subsection{Model selection}
\label{sec:model_selection}

Every target is fitted with the three models of \NFM{}: \Sone{}, one star with a
single RV for all epochs; \SBone{}, one star with an independent RV per epoch;
and \SBtwo{}, two stars sharing a metallicity, with two RVs per epoch and a
red-arm flux-ratio coefficient $\alpha$.

The parameters are searched within the following bounds:
\begin{itemize}
\item $3500\leq T_1, T_2\leq9100$~K,
\item $2.0\leq\log g_1, \log g_2\leq5.0$,
\item $-2.0\leq[\mathrm{M/H}]\leq0.5$,
\item $1\leq(\vsini)_1, (\vsini)_2\leq250\,\kms$,
\item $0\leq\alpha\leq1$.
\end{itemize}

In the spectral search, the primary is defined as the brighter red-arm source, enforcing $\alpha\leq1$. In the released catalogue, however, we enforce $q\leq1$, since the mass ratio is an intrinsic, band-independent property, whereas $\alpha$ depends on the observed band. The catalogued primary is therefore defined as the more massive star, allowing $\alpha$ to exceed unity in rare cases.

When a system appears in the LAMA stellar-parameter catalogue \citep{Li2024LAMA}, the search
starts from its LAMA primary temperature and rotation; otherwise, the search starts
from the median {LAMOST} temperature. These starting values only seed the
search and do not constrain the final solution.

The \SBtwo{} coarse search uses 2000 seven-dimensional Latin-hypercube template trials \citep{McKay1979}, logarithmic sampling in both projected rotations, and 21 initial values over $0\leq\alpha\leq1$. The 12 best solutions are locally optimized in both original and component-swapped labellings, followed by a dynamic-velocity refinement.

The first pass restricts RVs to $\pm500\,\kms$. If any of the three models yields an optimum with $|\mathrm{RV}|>400\,\kms$, the system is refitted using wider bounds of $\pm1000\,\kms$.

Raw classification minimizes the Bayesian information criterion \citep[BIC;][]{Schwarz1978},
\begin{equation}
\mathrm{BIC}=n_{\mathrm{eff}}\ln(1-S_{\mathrm{opt}}^{2})
+k\ln n_{\mathrm{eff}},
\label{eq:bic}
\end{equation}
where $0\leq S_{\mathrm{opt}}^2<1$ is the optimized multi-epoch correlation score defined in \NFM{}. The number of free parameters $k$ depends on the model evaluated over $M$ accepted epochs. For \Sone{}, $k=5$ (four stellar parameters plus one constant RV). For \SBone{}, $k=4+M$ (four stellar parameters plus $M$ independent RVs). For \SBtwo{}, $k=8+2M$ (two temperatures, two gravities, two rotations, one shared metallicity, one flux ratio $\alpha$, and $2M$ independent RVs). The term $n_{\mathrm{eff}}$ represents the effective number of independent data points, derived from the spectral autocorrelation across all epochs.

All quoted uncertainties originate as formal statistical errors: for the
template parameters, they describe the sharpness of the multi-epoch correlation
score peak around the best solution, while for $q$ and $\gamma$, they are
derived from the Wilson fit. However, these pure fit uncertainties do not
account for systematic effects, such as continuum normalization errors or the
mismatch between real stars and a discrete model grid. Because these raw
statistical errors are inherently optimistic, we impose a minimum floor on each
parameter uncertainty: 50~K for $T_1$ and $T_2$, 0.1~dex for $\log g_1$,
$\log g_2$ and $[\mathrm{M/H}]$, $1\,\kms$ for each \vsini{}, the larger of 0.01
and 10 per cent of the fitted value for $\alpha$, 0.01 for $q$, and
$0.1\,\kms$ for $\gamma$.

\subsection{Wilson post-processing}
\label{sec:postprocessing}

The model with the lowest BIC provides only an initial classification. For every proposed \SBtwo{} system, we then use the two measured RV sequences to fit the Wilson relation \citep{Wilson1941}
\begin{equation}
\mathrm{v}_{1,m}-\gamma=-q\bigl(\mathrm{v}_{2,m}-\gamma\bigr),
\qquad q\equiv\frac{M_2}{M_1},
\label{eq:wilson_relation}
\end{equation}
where $\mathrm{v}_{1,m}$ and $\mathrm{v}_{2,m}$ are the two component velocities in observation $m$, $q$ is the mass ratio, and $\gamma$ is the systemic velocity. The fit includes the uncertainties in both measured velocities \citep{York2004}.
If the fitted mass ratio exceeds unity, we exchange the labels so that the primary is the more massive star and $0<q\leq1$, with $\alpha$ replaced by $1/\alpha$. This exchange applies to the system as a whole. We do not swap
the component assignments at individual epochs in this work.
Ambiguous epoch assignments will be examined in future analyses
using orbital solutions.

The orbital phase does not appear in the Wilson relation, so the paired velocities determine $q$ and $\gamma$ without knowledge of a period, eccentricity, or any other Keplerian parameters. This is the central advantage of the Wilson test for a sparsely sampled survey catalogue.

If an epoch lacks a formal RV uncertainty, we adopt
the median uncertainty of the other epochs of that system.
We add $\sigma_{\rm cal}=1\,\kms$ in quadrature to each RV
uncertainty as an approximate allowance for small calibration scatter.
\citet{Zhang2021RVStandards} estimate a remaining calibration noise floor of
approximately $0.85\,\kms$, separately from their exposure-specific zero-point
corrections and associated uncertainties; we conservatively round this up to
$1\,\kms$.

Beyond this small scatter, the velocity pair of an epoch can depart
from the Wilson line for several reasons, such as a wavelength-calibration
error, components exchanged at that epoch, overlapping line patterns or
contamination of the spectrum. A calibration offset $\Delta$, for example,
adds $\Delta$ to both velocities, which shifts the pair perpendicular to
the line by at least $\Delta$
(see equation~\ref{eq:wilson_perpendicular_residual}). We reject an epoch,
with both its velocities, if its pair lies more than $4\sigma$ from a line
fitted without it, measured perpendicular to the line using both
uncertainties.

Rejecting too many epochs, however, is risky: discarding those that
contradict the relation could leave a subset that happens to lie on a line,
producing a spurious \SBtwo{}. We therefore reject at most
$\operatorname{round}(0.1N_t)$ of the $N_t$ valid pairs, so that about
90 per cent must support the Wilson relation. The cap thus trades completeness for purity: if more epochs of a genuine
binary are discrepant, the excess epochs stay in the fit, inflate the
scatter and hence $\sigma(q)$, and may cause the system to fail the final
criteria (Section~\ref{sec:final_class}).

Finally, the RV uncertainties are multiplied by a common
scale factor derived from the Wilson residuals.
Appendix~\ref{app:wilson_equations} gives the rejection criteria
and uncertainty scaling.

\begin{figure*}
\centering
\includegraphics[height=0.8\textheight,keepaspectratio]{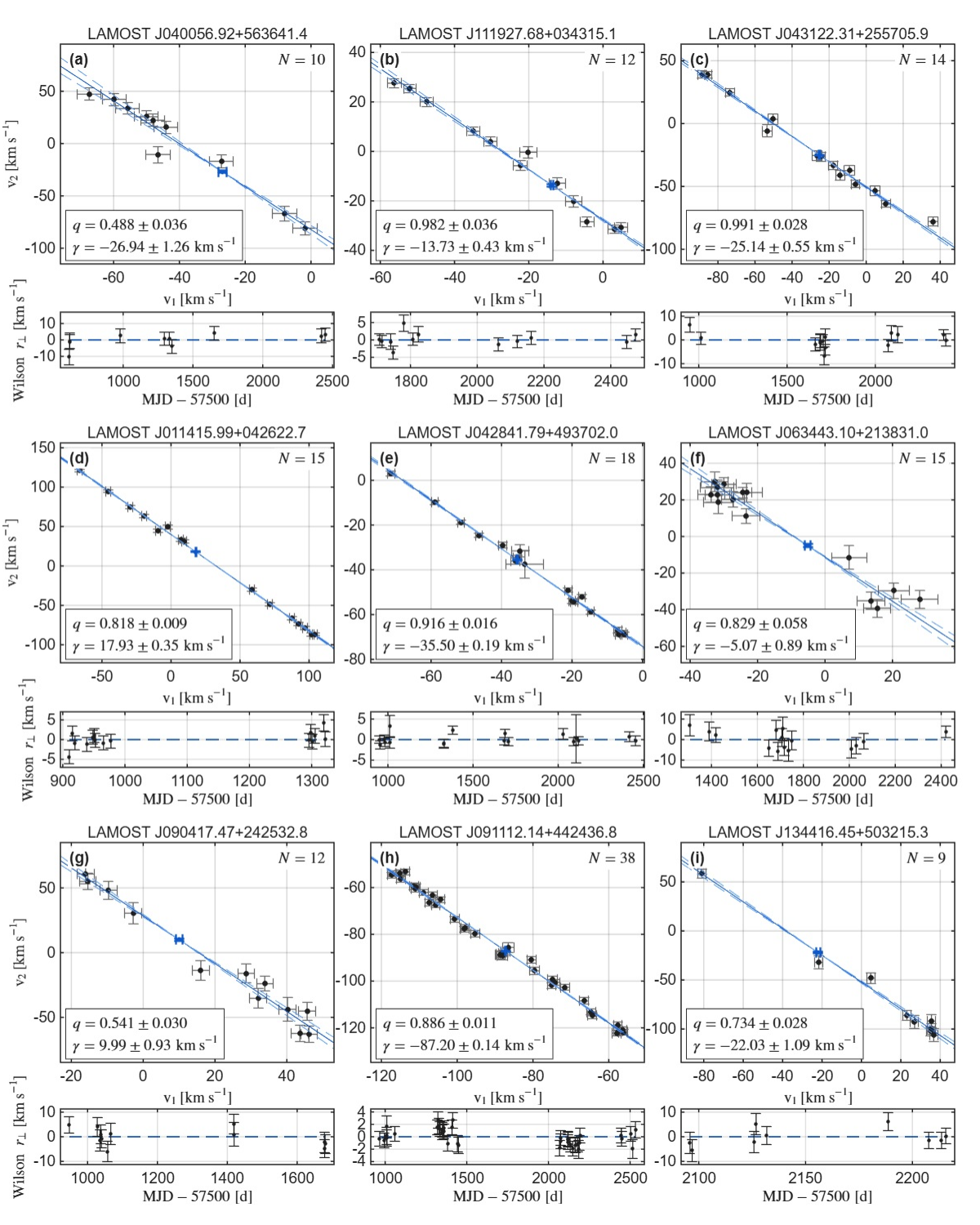}
\vspace{0mm}
\caption{\textbf{Nine randomly selected Wilson solutions from the final catalogue.} Upper panels show the \MESS{} RV pairs as black points with $1\sigma$ uncertainties, the fitted Wilson relation as a solid blue line, the $q\pm\sigma(q)$ relations as dashed blue lines, and the systemic-velocity point $(\gamma,\gamma)$ as a blue marker. Lower panels show the perpendicular residuals versus observing time, expressed as $\mathrm{MJD}-57\,500$ (UTC) in days, with the dashed zero line marking exact agreement with the fit. Here $N$ is the number of kept epoch pairs after outlier removal.
}
\label{fig:mess_examples}
\vspace{5mm}
\end{figure*}

Figure~\ref{fig:mess_examples} shows nine systems drawn at random from the final catalogue. They differ in the number of used epochs, in the velocity range they span, and in how evenly that range is covered. The upper panel of each pair is the Wilson plane itself. The lower panel shows the perpendicular residual from the fitted relation versus observing time, distinguishing isolated epoch departures from systematic drifts; zero residual indicates exact agreement with the fitted line.

\subsection{Determining the final class}
\label{sec:final_class}

The Wilson fit provides the quantities used to validate the two-component solution, while the initial BIC classification remains provisional. The final class is determined by three orbit-independent metrics:
\begin{itemize}
\item $q/\sigma(q)$: significance of the mass-ratio determination;
\item $K_{i,\mathrm{est}}/\sigma(K_{i,\mathrm{est}})$: significance of the estimated velocity amplitude for each component. Each ratio grows with a wider velocity
range, more used epochs and more precise RVs (Appendix~\ref{app:wilson_equations});
\item pre-scaling $\chi_\nu^2$: consistency of the RV pairs with a single Wilson relation.
\end{itemize}

Regardless of its provisional BIC class, a system must satisfy $0.02\leq q\leq1$, $q/\sigma(q)>3$,
and have at most one measured RV within one per cent of the
velocity search boundary. It must then pass a class-dependent validation criterion:
\begin{itemize}
\item \textbf{Upgrading from \Sone{}.} \emph{Both} components satisfy
$K_{i,\mathrm{est}}/\sigma(K_{i,\mathrm{est}})>20$, together with either $q/\sigma(q)>10$
or $\chi_\nu^2<3$;
\item \textbf{Upgrading from \SBone{}.} As for \Sone{}, but with $\chi_\nu^2<10$, since one velocity sequence has already been established;
\item \textbf{Confirming an \SBtwo{}.} \emph{At least one} component satisfies
$K_{i,\mathrm{est}}/\sigma(K_{i,\mathrm{est}})>20$, together with either $q/\sigma(q)>10$
or $\chi_\nu^2<10$.
\end{itemize}
Thus, a well-constrained mass ratio can replace the $\chi_\nu^2$ requirement, but not the velocity-amplitude criterion. Appendix~\ref{app:classification_gate} gives the full formal definition.

These rules reshape the sample substantially: only
\MESSRawSBtwoConfirmedN{} of the \MESSFinalSBtwoN{} released systems were
preferred as \SBtwo{} by the BIC, while \MESSUpgradedTotalN{} were recovered from
the \Sone{} or \SBone{} classes.
Conversely, \MESSRawSBtwoDowngradedN{} BIC-preferred \SBtwo{} systems were rejected because their RVs did not follow a single Wilson relation.
Thus, the binaries are ultimately identified by the period-independent velocity tests rather than by spectral model comparison alone.

One further test guards against a false relation built from two widely separated
groups of velocities, through which a straight line can look convincing even
when neither group supports the fitted slope on its own. Whenever the largest
gap along the Wilson line exceeds half the sampled range, the system remains an
\SBtwo{} only if at least one group holds three or more observations, agrees
well enough with the line fitted to the complete system, and by itself yields a
positive mass ratio consistent with the complete-system value.
Appendix~\ref{app:coverage_gate} gives the exact conditions and the rules that
reassign a failed system to \Sone{} or \SBone{}.

\section{The \SBtwo{} catalogue}
\label{sec:sb2_catalog}
The final classification includes \MESSFinalSBtwoN{} \SBtwo{} systems. For each system, Tables~\ref{tab:template_catalog_example} and \ref{tab:epoch_catalog_example} list $N_t$, the number of valid velocity pairs that enter the Wilson fit, and $N_u$, the number that survive the outlier rejection of Section~\ref{sec:postprocessing}. Summed over the catalogue, \MESSEpochRetentionFraction{} per cent of the valid velocity pairs are kept.

The catalogue is released as four machine-readable tables, all
cross-referenced by serial number and LAMOST designation.
The four products contain, respectively, system identifiers and external
classifications, fitted templates, measurements at the used epochs, and Wilson
mass ratios and systemic velocities
(Tables~\ref{tab:system_catalog_example},
\ref{tab:template_catalog_example},
\ref{tab:epoch_catalog_example} and
\ref{tab:wilson_catalog_example}).

\begin{figure*}
\centering
\includegraphics[width=0.8\textwidth]{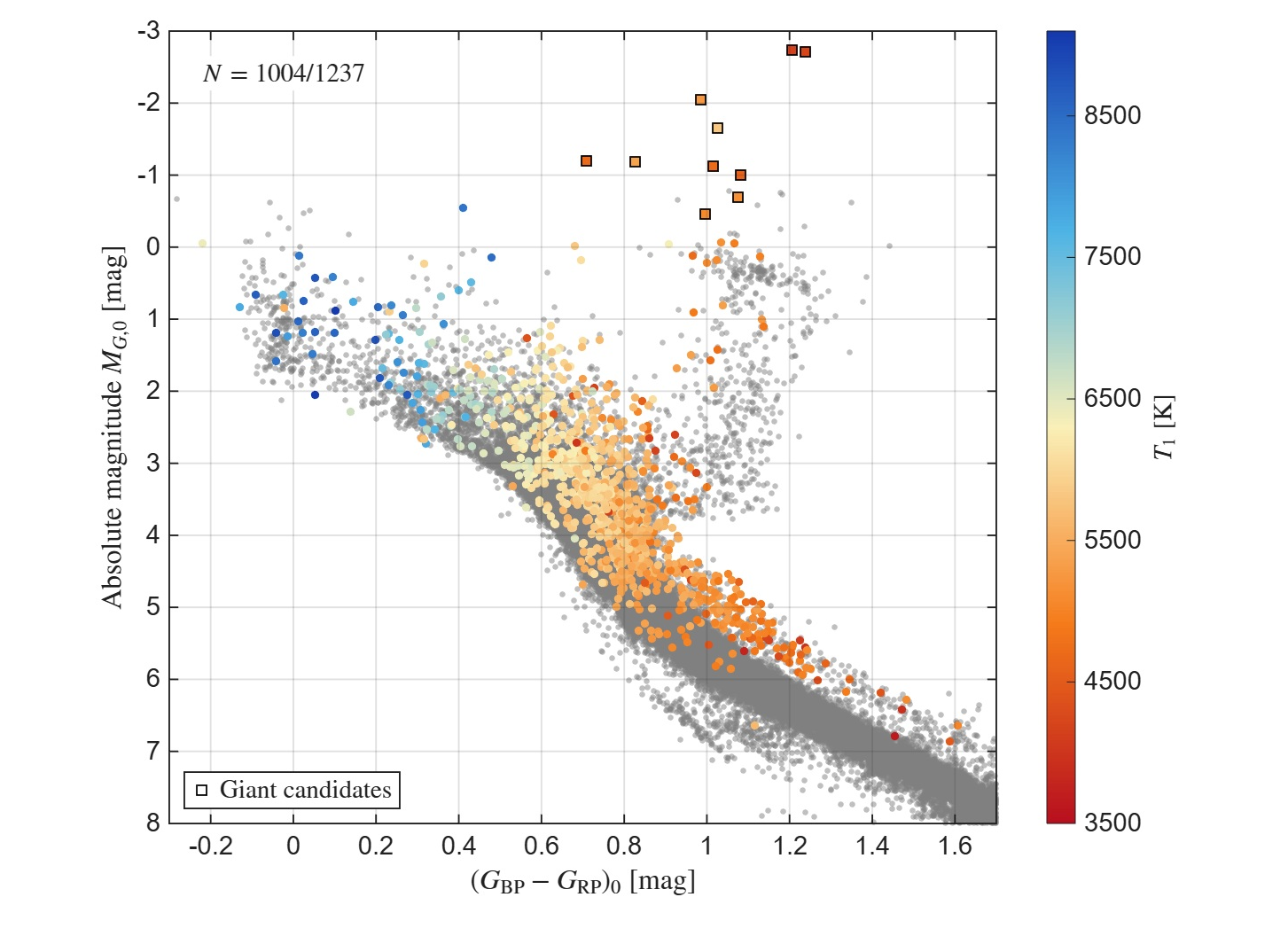}
\caption{\textbf{The catalogue on the extinction-corrected Gaia CMD.} The 1004 systems with all required Gaia quantities, coloured by the
fitted primary temperature $T_1$; squares mark the ten giant
candidates of Section~\ref{sec:giant_candidates}. Grey points are stars
within 100~pc.}
\label{fig:gaia_cmd}
\end{figure*}

Extinction-corrected Gaia colour and absolute magnitude are available for 1004 of the \MESSFinalSBtwoN{} systems;
the rest lack one or more of the photometric, distance, or extinction measurements that the correction requires. Figure~\ref{fig:gaia_cmd} places this subset on the colour--magnitude diagram (CMD) together with a reference sample of stars within 100~pc,\footnote{\url{https://www.cosmos.esa.int/web/gaia/edr3-gcns}} and colours each catalogue system by its fitted primary temperature $T_1$ \citep{GaiaCollaboration2021GCNS,Andrae2023GSPPhot}. The fitted temperatures increase towards bluer colours, as expected.
The comparison is genuinely external: no Gaia quantity enters the \MESS{} fit or the classification. Each Gaia point describes the combined light of an unresolved pair, whereas $T_1$ describes one component alone.
The catalogue is therefore not expected to trace the reference sequence exactly, and its position above the main sequence is in part the consequence of two stars sharing one point. A conspicuous example is LAMOST J055618.70+240406.9, near
$(G_{\rm BP}-G_{\rm RP})_0\simeq0$ and $M_{G,0}\simeq0.8$ in
Figure~\ref{fig:gaia_cmd}.
Its marker colour indicates the fitted primary temperature,
$T_1\simeq5550$~K, but the hotter secondary
($T_2\simeq7200$~K, $\alpha\simeq3.5$) dominates the red-arm light.
The Wilson fit to the co-added spectra gives a mass ratio
of $0.947\pm0.059$, consistent with equal masses.

The fitted temperatures,
surface gravities and rotation
speeds describe the templates that best match the stellar spectra
and are used to measure the component RVs. They have not been
independently validated as stellar parameters. They therefore should be read as properties of the fitted templates,
rather than measurements of the stellar atmospheres.

\begin{figure*}
\noindent\makebox[\textwidth][l]{\hspace{-13mm}\includegraphics[width=1.09\textwidth]{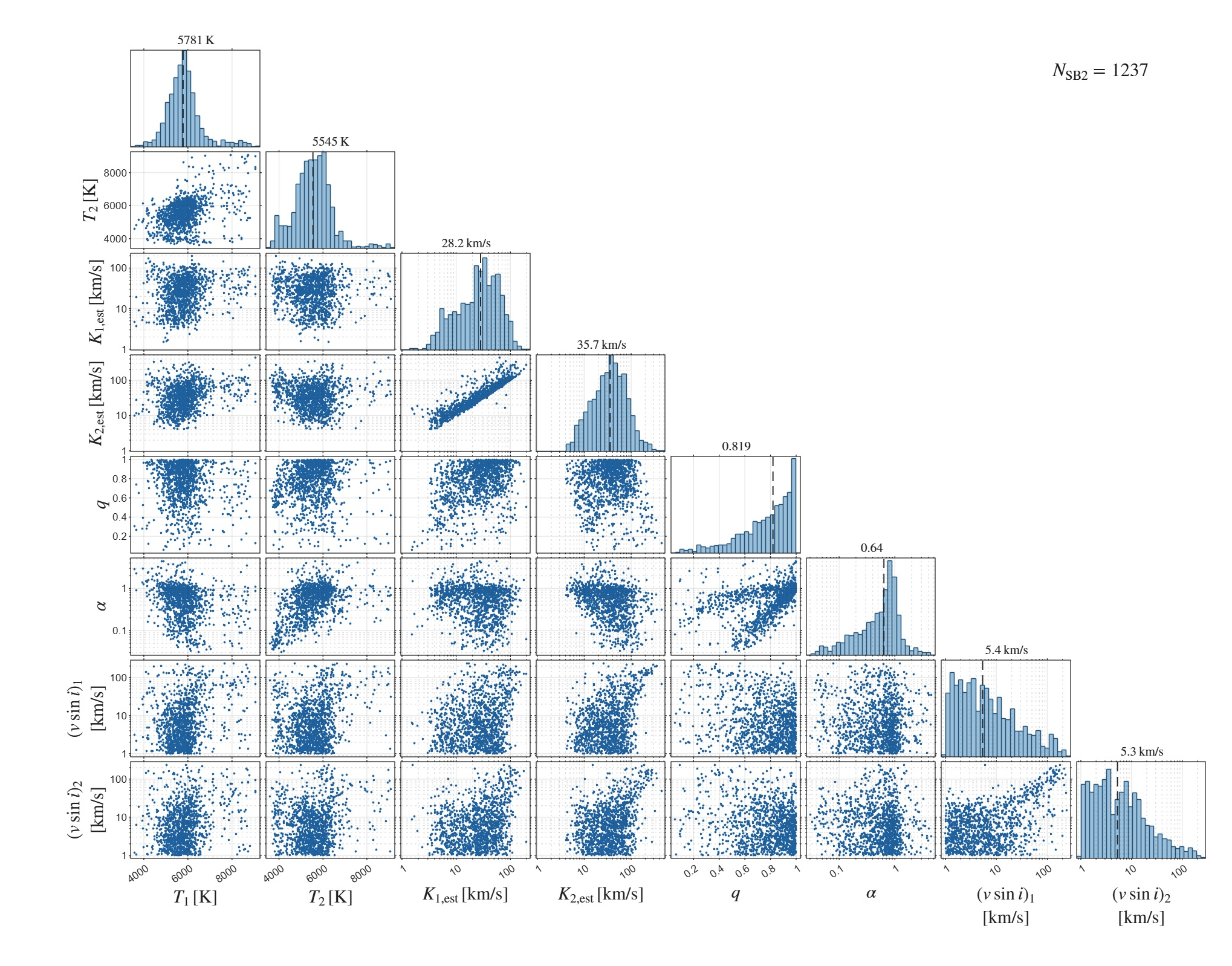}}
\vspace{-6mm}
\caption{Corner plot of the main catalogue quantities.
The diagonal panels show the different distributions, with their
medians marked, and the lower panels show all pairwise scatter plots
of $T_1$, $T_2$, $K_{1,\mathrm{est}}$, $K_{2,\mathrm{est}}$, $q$,
$\alpha$, $(\vsini)_1$, and $(\vsini)_2$.
Logarithmic axes are used for both effective velocity amplitudes,
$\alpha$, and both projected rotation speeds; temperatures and $q$
are shown linearly.
The figure uses the \MESSFinalSBtwoN{}-system sample, with
panels involving $\alpha$ excluding the
\MESSCornerAlphaOmittedN{} systems with $\alpha>5$.
The $\alpha$--$q$ plane shows two distinct branches, with the lower
branch following the expected main-sequence trend.}

\vspace{5mm}
\label{fig:corner}
\end{figure*}

\begin{figure*}
\centering
\includegraphics[width=0.9\textwidth]{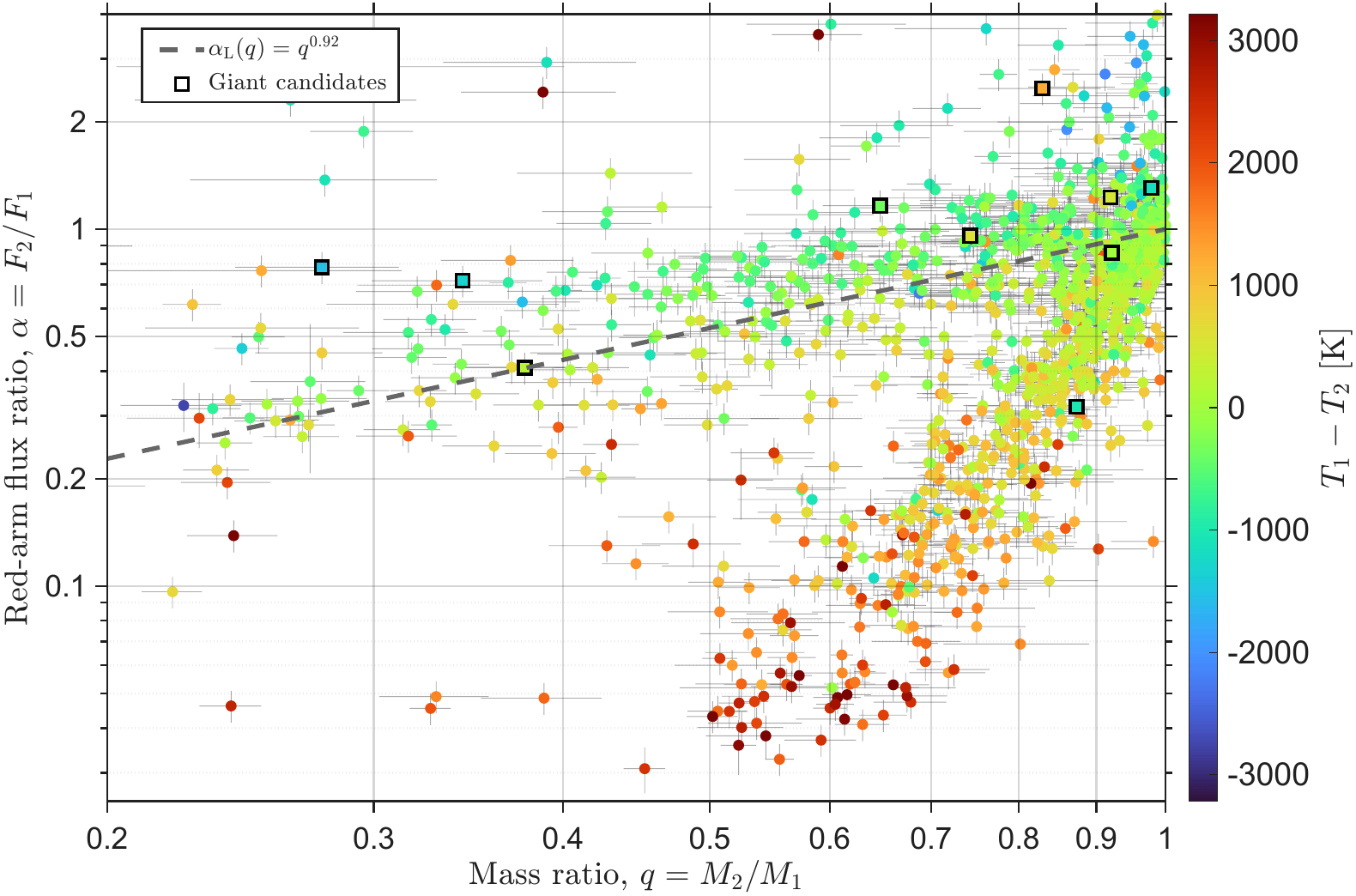}
\caption{\textbf{Red-arm flux ratio as a function of mass ratio.}
Each system is coloured by the fitted temperature difference $T_1-T_2$;
squares mark the ten giant candidates of Section~\ref{sec:giant_candidates}.
The grey dashed line shows the Lucy relation,
$\alpha_{\text{\tiny L}}=q^{0.92}$.
The panel shows 1205 of the 1237 \SBtwo{} systems;
32 fall outside the displayed ranges.}
\label{fig:alpha_q_t1_t2}
\end{figure*}

Figure~\ref{fig:corner} summarizes the main catalogue quantities:
the component temperatures $T_1$ and $T_2$, effective velocity
amplitudes $K_{1,\mathrm{est}}$ and $K_{2,\mathrm{est}}$, mass ratio
$q$, flux ratio $\alpha$, and projected rotation speeds
$(\vsini)_1$ and $(\vsini)_2$, of the fitted templates.
The effective velocity amplitudes are derived from the RV scatter
of each component (Appendix~\ref{app:wilson_equations}).
The $\alpha$--$q$ plane shows two distinct branches, shown in more detail in
Figure~\ref{fig:alpha_q_t1_t2} and discussed in Section~\ref{sec:discussion}.

The systems product, shown in Table~\ref{tab:system_catalog_example}, holds the
identifiers, including the Gaia source ID and the TESS Input Catalog (TIC) identifier where a match exists,
together with the external information collected for each target: the Gaia
colour and absolute magnitude where they are available, and the adopted Gaia and
TESS class combinations, whose abbreviations are defined in
Table~\ref{tab:external_codes}. The colour and magnitude are the
extinction-corrected values wherever the correction can be made, and the
observed values otherwise; the $G$-band extinction $A_G$ and the reddening
$E(G_{\rm BP}-G_{\rm RP})$ are released alongside them, so that the observed
values can be recovered.

\begin{table*}
\centering
\caption{External information for the targets.}
\label{tab:system_catalog_example}
{\catalogtablesize
\setlength{\tabcolsep}{2.0pt}
\renewcommand{\arraystretch}{1.14}
\begin{tabular}{@{}cV cV cV cV cV cV cV cV cV c@{}}
\toprule
\multicolumn{1}{cV}{No.} &
\multicolumn{1}{cV}{LAMOST ID} &
\multicolumn{1}{cV}{\shortstack{Gaia source\\ID}} &
\multicolumn{1}{cV}{\shortstack{$M_{G,0}$\\$[\mathrm{mag}]$}} &
\multicolumn{1}{cV}{\shortstack{$A_G$\\$[\mathrm{mag}]$}} &
\multicolumn{1}{cV}{\shortstack{$(G_{\rm BP}-G_{\rm RP})_0$\\$[\mathrm{mag}]$}} &
\multicolumn{1}{cV}{\shortstack{$E(G_{\rm BP}-G_{\rm RP})$\\$[\mathrm{mag}]$}} &
\multicolumn{1}{cV}{Gaia class} &
\multicolumn{1}{cV}{TIC} &
\multicolumn{1}{c}{TESS class} \\
\midrule
1 & J054717.13-005549.4 & 3218173541254800896
  & 3.408 & 0.0003 & 0.710 & 0.0002 & --  & 176469014 & ROT \\
2 & J054542.25-012115.8 & 3218135019692518144
  & 2.697 & 1.6769 & 0.525 & 0.9193 & --  & 72920863  & --  \\
3 & J053557.63-001856.3 & 3220789000243536256
  & 2.053 & 0.3024 & 0.053 & 0.1606 & --  & 427449789 & ROT \\
4 & J053410.04-001539.7 & 3220799209381987840
  & 6.644 & 0.5278 & 1.116 & 0.2825 & --  & 713003770 & ROT \\
5 & J053443.60-010012.5 & 3217652819421280896
  & 2.529 & 0.0499 & 0.342 & 0.0266 & SB1 & 427377473 & ROT \\
\multicolumn{10}{c}{$\vdots$} \\
\bottomrule
\end{tabular}
\par\vspace{2pt}
\begin{minipage}{0.98\textwidth}
\catalogtablesize
\textit{Notes.} Shown are the first five rows of the full online
machine-readable table. Extinction-corrected values $M_{G,0}$ and $(G_{\rm BP}-G_{\rm RP})_0$ are given
where extinction is available, and observed values otherwise; $A_G$ and
$E(G_{\rm BP}-G_{\rm RP})$ allow the observed values to be recovered.
Absolute magnitudes use the inverse parallax when positive, and the GSP-Phot distance otherwise. For external-catalogue abbreviations see Table~\ref{tab:external_codes}.
\end{minipage}
}
\end{table*}

The templates product, shown in Table~\ref{tab:template_catalog_example},
gives $N_t$ and $N_u$, defined at the start of this section,
followed by the fitted template parameters of both components, each with its
adopted $1\sigma$ uncertainty. Component 1 is always the more massive star, based on the
Wilson solution rather than on the spectral fit.

\begin{table*}
\centering
\caption{
The parameters of the two templates and their adopted uncertainties. }
\label{tab:template_catalog_example}
{\catalogtablesize
\setlength{\tabcolsep}{2pt}
\renewcommand{\arraystretch}{1.18}
\begin{tabular}{@{}cV cV cV cV cV cV cV cV cV cV cV cV cV cV cV cV cV cV cV c@{}}
\toprule
\multicolumn{1}{cV}{No.} &
\multicolumn{1}{cV}{LAMOST ID} &
\multicolumn{1}{cV}{$N_t$} &
\multicolumn{1}{cV}{$N_u$} &
\multicolumn{1}{cV}{\shortstack{$T_1$\\$[\mathrm{K}]$}} &
\multicolumn{1}{cV}{$\pm$} &
\multicolumn{1}{cV}{\shortstack{$T_2$\\$[\mathrm{K}]$}} &
\multicolumn{1}{cV}{$\pm$} &
\multicolumn{1}{cV}{$\log g_1$} &
\multicolumn{1}{cV}{$\pm$} &
\multicolumn{1}{cV}{$\log g_2$} &
\multicolumn{1}{cV}{$\pm$} &
\multicolumn{1}{cV}{$[\mathrm{M/H}]$} &
\multicolumn{1}{cV}{$\pm$} &
\multicolumn{1}{cV}{\shortstack{$(\vsini)_1$\\$[\mathrm{km\,s^{-1}}]$}} &
\multicolumn{1}{cV}{$\pm$} &
\multicolumn{1}{cV}{\shortstack{$(\vsini)_2$\\$[\mathrm{km\,s^{-1}}]$}} &
\multicolumn{1}{cV}{$\pm$} &
\multicolumn{1}{cV}{$\alpha$} &
\multicolumn{1}{c}{$\pm$} \\
\midrule
1 & J054717.13-005549.4 & 15 & 13 &
6000 & 50 & 6050 & 50 &
3.0 & 0.1 & 3.5 & 0.1 &
$-0.6$ & 0.1 &
5.9 & 1.0 & 2.9 & 1.0 &
0.80 & 0.08 \\
2 & J054542.25-012115.8 & 10 & 9 &
5950 & 50 & 5050 & 50 &
2.8 & 0.1 & 3.4 & 0.1 &
$-0.7$ & 0.1 &
1.0 & 1.0 & 1.2 & 1.0 &
0.10 & 0.01 \\
3 & J053557.63-001856.3 & 17 & 17 &
9050 & 50 & 8350 & 50 &
3.0 & 0.1 & 2.8 & 0.1 &
$-0.6$ & 0.1 &
99.7 & 6.3 & 95.5 & 7.3 &
0.88 & 0.10 \\
4 & J053410.04-001539.7 & 16 & 14 &
5650 & 50 & 4000 & 50 &
3.5 & 0.1 & 4.3 & 0.1 &
$-0.7$ & 0.1 &
11.2 & 1.0 & 1.0 & 1.0 &
0.43 & 0.04 \\
5 & J053443.60-010012.5 & 20 & 18 &
7650 & 50 & 4000 & 50 &
2.8 & 0.1 & 4.0 & 0.1 &
0.0 & 0.1 &
5.1 & 1.0 & 30.8 & 1.0 &
0.05 & 0.01 \\
\multicolumn{20}{c}{$\vdots$} \\
\bottomrule
\end{tabular}
\par\vspace{2pt}
\begin{minipage}{0.98\textwidth}
\catalogtablesize
\textit{Notes.} Shown are the first five rows of the full online machine-readable table.
\end{minipage}
}
\end{table*}

\begin{table*}
\centering
\caption{
Mid-observation times ($\mathrm{MJD}-57\,500$, UTC), exposure spans, velocity pairs and uncertainties for each used epoch of each target.
}

\label{tab:epoch_catalog_example}
{\catalogtablesize
\setlength{\tabcolsep}{0.45pt}
\renewcommand{\arraystretch}{1.22}
\resizebox{\textwidth}{!}{%
\begin{tabular}{@{}cV cV cV cV cV cV cV cV cV cV c@{}}
\toprule
\multicolumn{1}{cV}{No.} &
\multicolumn{1}{cV}{LAMOST ID} &
\multicolumn{1}{cV}{$N_t$} &
\multicolumn{1}{cV}{$N_u$} &
\multicolumn{1}{cV}{${\rm SNR}_R$} &
\multicolumn{1}{cV}{\shortstack{${\rm MJD}-57\,500$\\$[\mathrm{d}]$}} &
\multicolumn{1}{cV}{\shortstack{Exposure span\\$[\mathrm{h}]$}} &
\multicolumn{1}{cV}{\shortstack{${\rm v}_1$\\$[\mathrm{km\,s^{-1}}]$}} &
\multicolumn{1}{cV}{\shortstack{$\sigma_1$\\$[\mathrm{km\,s^{-1}}]$}} &
\multicolumn{1}{cV}{\shortstack{${\rm v}_2$\\$[\mathrm{km\,s^{-1}}]$}} &
\multicolumn{1}{c}{\shortstack{$\sigma_2$\\$[\mathrm{km\,s^{-1}}]$}} \\
\midrule
1 & J054717.13-005549.4 & 15 & 13 & 112.9,91.4,237.5,$\ldots$ & 1687.697,2095.610,2415.723,$\ldots$ & 1.12,1.07,1.05,$\ldots$ & $-4.36$,5.01,$-19.83$,$\ldots$ & 1.95,1.93,1.91,$\ldots$ & $-20.36$,$-28.12$,$-0.63$,$\ldots$ & 2.04,2.00,1.97,$\ldots$ \\
2 & J054542.25-012115.8 & 10 & 9 & 56.1,75.1,86.2,$\ldots$ & 1766.491,1660.812,1687.697,$\ldots$ & 1.10,1.33,1.12,$\ldots$ & 14.96,51.68,67.20,$\ldots$ & 2.22,2.31,2.18,$\ldots$ & 100.98,50.77,16.10,$\ldots$ & 4.59,5.72,3.54,$\ldots$ \\
3 & J053557.63-001856.3 & 17 & 17 & 134.5,76.7,260.3,$\ldots$ & 2397.774,2369.844,1660.812,$\ldots$ & 1.07,1.43,1.33,$\ldots$ & 133.46,145.93,121.81,$\ldots$ & 2.54,3.56,2.26,$\ldots$ & $-74.08$,$-99.93$,$-66.48$,$\ldots$ & 2.72,3.78,2.38,$\ldots$ \\
4 & J053410.04-001539.7 & 16 & 14 & 64.6,84.2,120.8,$\ldots$ & 2119.555,2095.610,2397.774,$\ldots$ & 1.07,1.07,1.07,$\ldots$ & 36.80,36.67,39.29,$\ldots$ & 2.24,2.05,2.31,$\ldots$ & 91.60,87.67,42.13,$\ldots$ & 2.22,2.21,2.47,$\ldots$ \\
5 & J053443.60-010012.5 & 20 & 18 & 116.0,246.3,235.9,$\ldots$ & 2506.478,1358.632,2415.723,$\ldots$ & 1.08,0.72,1.05,$\ldots$ & 28.95,6.08,58.14,$\ldots$ & 2.44,2.41,2.41,$\ldots$ & 30.92,72.33,$-15.94$,$\ldots$ & 5.35,5.97,6.93,$\ldots$ \\
\multicolumn{11}{c}{$\vdots$} \\
\bottomrule
\end{tabular}
}
\par\vspace{2pt}
\begin{minipage}{0.98\textwidth}
\catalogtablesize
\textit{Notes.} Shown are the first five rows of the full online machine-readable table. Each row
presents one system, and each of the seven right-hand fields is a vector with one
entry per used epoch. The MJD values use UTC. Exposure spans are in hours, include gaps between exposures, and correspond entry by entry to the MJD vector. Only
the $N_u$ used epochs are released.
\end{minipage}
}
\end{table*}

For each epoch used in the Wilson fit,
Table~\ref{tab:epoch_catalog_example} lists the red-arm SNR, the LAMOST
mid-observation time (\texttt{DATE-OBS}) expressed as $\mathrm{MJD}-57\,500$
(UTC) \citep{LAMOSTDR11MRDoc}, the exposure span, and both component RVs
with their uncertainties. The span runs from the start of the first
contributing red exposure to the end of the last, including gaps, and
has a median of 1.13~h.

The Wilson product gives each system its mass ratio and
systemic velocity, with their scaled uncertainties, together
with a selection flag distinguishing BIC-preferred \SBtwo{}
systems from systems promoted from \Sone{} or \SBone{}
by the final Wilson-based rules (Table~\ref{tab:wilson_catalog_example}).
A system is identified as \SBtwo{} only if it passes each of the  criteria of Section~\ref{sec:final_class}.
With the adopted uncertainty floors, the median relative
uncertainties are $3.8$\% and $10.0$\%  for the mass ratio $q$ and the flux ratio $\alpha$, respectively.

\begin{table}
\centering
\caption{Mass ratios and systemic velocities of the 1237 \SBtwo{} systems, with their selection basis.}
\label{tab:wilson_catalog_example}
{\catalogtablesize
\setlength{\tabcolsep}{2.5pt}
\renewcommand{\arraystretch}{1.2}
\begin{tabular}{@{}cV cV cV cV cV cV c@{}}
\toprule
\multicolumn{1}{cV}{No.} &
\multicolumn{1}{cV}{LAMOST ID} &
\multicolumn{1}{cV}{$q$} &
\multicolumn{1}{cV}{$\sigma_q$} &
\multicolumn{1}{cV}{\shortstack{$\gamma$\\$[\mathrm{km\,s^{-1}}]$}} &
\multicolumn{1}{cV}{\shortstack{$\sigma_\gamma$\\$[\mathrm{km\,s^{-1}}]$}} &
\multicolumn{1}{c}{Selection} \\
\midrule
1 & J054717.13-005549.4 & 0.94 & 0.02 & $-12.7$ & 0.4 & BIC \\
2 & J054542.25-012115.8 & 0.59 & 0.04 & 48.7 & 0.7 & Promoted \\
3 & J053557.63-001856.3 & 0.86 & 0.07 & 34.9 & 3.7 & Promoted \\
4 & J053410.04-001539.7 & 0.06 & 0.02 & 40.3 & 0.6 & BIC \\
5 & J053443.60-010012.5 & 0.66 & 0.04 & 32.2 & 0.7 & Promoted \\
\multicolumn{7}{c}{$\vdots$} \\
\bottomrule
\end{tabular}
\par\vspace{2pt}
\begin{minipage}{0.98\columnwidth}
\catalogtablesize
\textit{Notes.} Shown are the first five rows of the full online machine-readable table.
All listed systems pass the final selection rules.
BIC denotes a system initially classified as \SBtwo{} by BIC.
Promoted denotes a system initially classified as \Sone{} or \SBone{}
and promoted to \SBtwo{} by these rules.
\end{minipage}
}
\end{table}

Figure~\ref{fig:alpha_q_t1_t2} shows the red-arm flux ratio, $\alpha$, as a
function of the mass ratio, $q$, colour-coded by the temperature difference
between the two templates of each system, $T_1-T_2$ ($\alpha$ and the
temperatures from Table~\ref{tab:template_catalog_example}, $q$ from
Table~\ref{tab:wilson_catalog_example}). Two distinct branches are
visible. The lower one is most likely populated by binaries with both
components on the main sequence. Along this branch, $\alpha$ increases and
$T_1-T_2$ decreases towards higher $q$, as expected from the main-sequence
mass--luminosity and mass--temperature relations
\citep[e.g.][]{Eker2018MassLuminosity}.
Binaries above the lower branch have larger $\alpha$ than
main-sequence pairs of the same $q$, indicating that the secondary is
brighter, and probably larger, than expected for its main-sequence mass.

\section{Cross-match with previously published catalogues}
\label{sec:external_methods}
Tables~\ref{tab:gaia_class_distribution} and \ref{tab:tess_class_distribution} list the mutually exclusive Gaia and TESS class combinations found in the catalogue, using the codes defined in Table~\ref{tab:external_codes}.
For Gaia, a primary DR3 identifier is positionally validated where available and queried against the non-single-star orbit, acceleration, spectroscopic and variability tables \citep{GaiaCollaboration2023DR3,GaiaCollaboration2023NSS,Gosset2025GaiaSpectro,Mowlavi2023GaiaEB}.\footnote{\url{https://gea.esac.esa.int/archive/}}
For TESS \citep{Ricker2015TESS}, the eclipsing-binary label is the exact-TIC union of the sectors 1--26 catalogue of \citet{Prsa2022TESSEB}\footnote{\url{https://archive.stsci.edu/hlsp/tess-ebs}} and the new- and known-eclipsing-binary tables of \citet{Kostov2025TESS10K};\footnote{\url{https://cdsarc.cds.unistra.fr/viz-bin/cat/J/ApJS/279/50}} the larger target-search table is not treated as a validated eclipsing-binary list.
The rotational-variable label uses the complete adopted-period table of version~2 of the TESS All-Sky Rotation Survey \citep[TARS;][]{Boyle2026TARS}.\footnote{\url{https://zenodo.org/records/19917941}}
The external classifications are useful context for individual systems and a source for follow-up targets.

\begin{table}
\centering
\caption{External-catalogue abbreviations and classification codes used in the catalogue tables.}
\label{tab:external_codes}
{\footnotesize
\setlength{\tabcolsep}{2.0pt}
\renewcommand{\arraystretch}{1.02}
\begin{tabularx}{\columnwidth}{@{}lV lV >{\raggedright\arraybackslash}X@{}}
\toprule
\multicolumn{1}{cV}{Catalogue} &
\multicolumn{1}{cV}{Code} &
\multicolumn{1}{c}{Definition} \\
\midrule
Gaia & \texttt{ASO} & Astrometric orbit, acceleration or variability-induced mover \\
Gaia & \texttt{AS1} & \texttt{AstroSpectroSB1} solution \\
Gaia & \texttt{ASS} & Other combined astrometric--spectroscopic solution \\
Gaia & \texttt{SB1} & Single-lined spectroscopic binary \\
Gaia & \texttt{SB2} & Double-lined spectroscopic binary \\
Gaia/TESS & \texttt{EB} & Eclipsing binary \\
TESS & \texttt{ROT} & Rotational variable \\
TESS & \texttt{TIC} & TESS Input Catalog identifier \\
\bottomrule
\end{tabularx}
}
\end{table}

\begin{table}
\centering
\caption{Mutually exclusive adopted Gaia class combinations in the 1237-system catalogue.}
\label{tab:gaia_class_distribution}
\begin{tabular}{@{}cV cV c@{}}
\toprule
\multicolumn{1}{cV}{Gaia class} &
\multicolumn{1}{cV}{$N$} &
\multicolumn{1}{c}{Fraction [per cent]} \\
\midrule
\MESSGaiaClassRows
\bottomrule
\end{tabular}
\end{table}

\begin{table}
\centering
\caption{Mutually exclusive adopted TESS class combinations in the 1237-system catalogue.}
\label{tab:tess_class_distribution}
\begin{tabular}{@{}cV cV c@{}}
\toprule
\multicolumn{1}{cV}{TESS class} &
\multicolumn{1}{cV}{$N$} &
\multicolumn{1}{c}{Fraction [per cent]} \\
\midrule
\MESSTessClassRows
\bottomrule
\end{tabular}
\end{table}
\par\addvspace{6pt}

\begin{figure*}
\centering
\includegraphics[height=0.75\textheight,keepaspectratio]{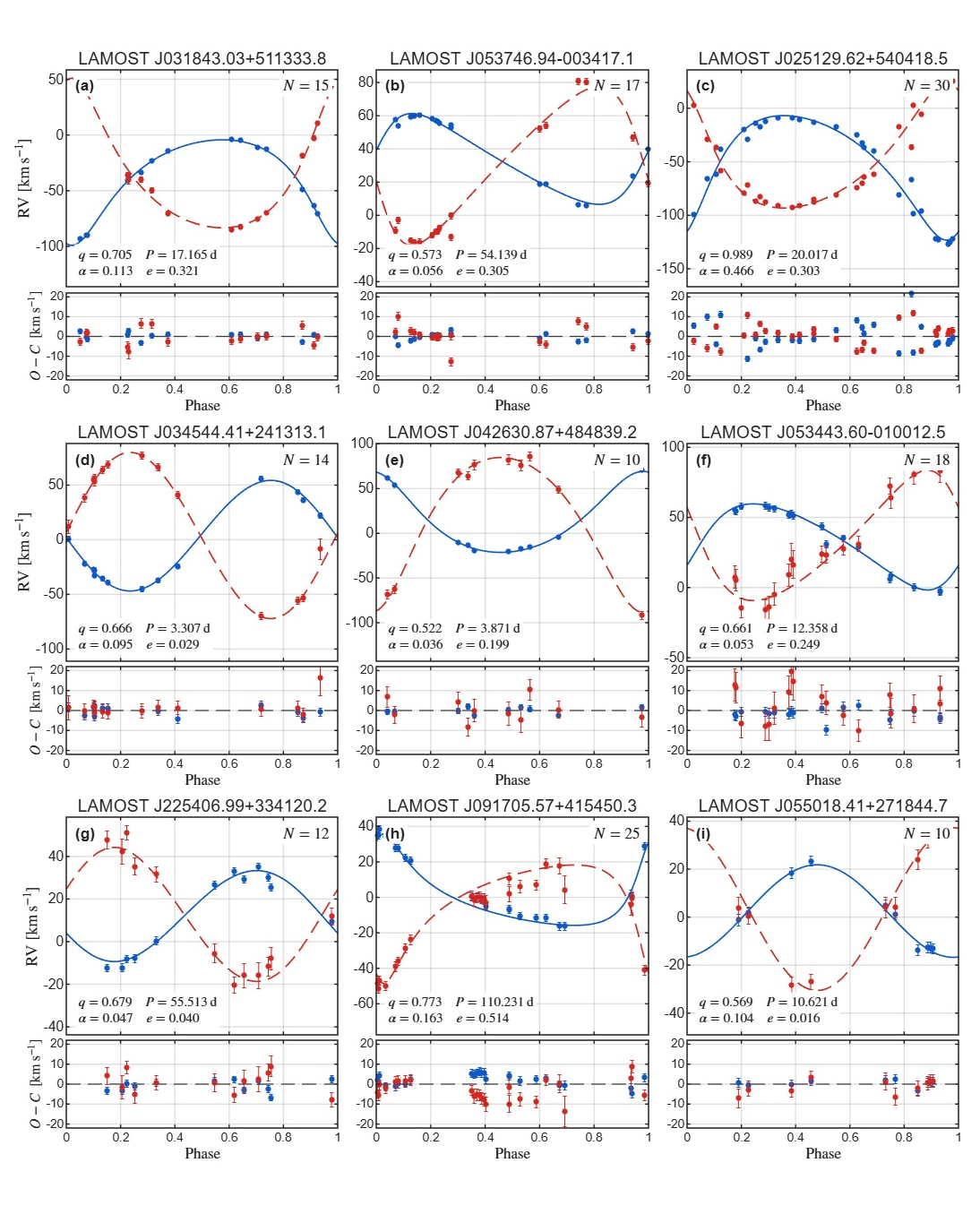}
\vspace{-8mm}
\caption{
\textbf{\MESS{} velocities compared with Gaia DR3 \SBone{} orbits for
nine randomly selected systems.} Blue and red points show the \MESS{} velocities of the primary and secondary, respectively; solid blue and dashed-red curves show the corresponding Gaia-constrained orbital models (see Section~\ref{sec:external_methods} for details). Lower panels show the residuals. $N$ is the number of used \MESS{} epochs.
}
\label{fig:gaia_sb1_orbits}
\end{figure*}

Gaia classifies \MESSGaiaExactSBoneN{} of our \SBtwo{} systems as \SBone{} binaries with full orbital solutions, allowing our RV measurements to be tested
against an independent analysis of independent data \citep{GaiaCollaboration2023NSS}. We used the Gaia period, eccentricity and argument of periastron to derive
the primary semi-amplitude and a phase offset for these systems,
allowing
for the Gaia period uncertainty.
Figure~\ref{fig:gaia_sb1_orbits} displays the solutions of nine randomly selected systems.

The figure shows how well our \SBtwo{} velocities fit the Gaia elements.
Eight of the nine systems have $\alpha<0.2$, and the ninth has $\alpha\simeq0.47$. That \MESS{} detects these secondaries, which Gaia did not, shows the advantage of LAMOST's longer exposures and larger collecting area, which provide higher SNR
\citep{Guo2025LAMOSTOrbits}.

A full orbital analysis of LAMOST \SBone{} and \SBtwo{} systems is deferred to a follow-up paper within this series.
For systems with published \SBtwo{} orbits, we therefore focus
on the mass-ratio comparisons with Gaia and \citet{Guo2025LAMOSTOrbits} in the next section.

\section{Comparison with published \SBtwo{} mass ratios}
\label{sec:k24_comparison}

\citet{Kovalev2024catalog} searched the same survey for double-lined binaries by a different route. They fitted each observed spectrum separately with both a single-star and a binary spectral model. When two line systems at different velocities are forced into a single-star model, their separation can appear as an artificially large fitted projected rotational velocity, $(\vsini)_0$. Their main selection therefore compared $(\vsini)_0$ with $(\vsini)_1+(\vsini)_2$ from the binary fit, together with the improvement of the binary fit and RV-based quality cuts. Their candidates were thus selected from individual-epoch spectral fits, whereas \MESS{} selects one template pair jointly from all epochs and then tests whether the paired velocities follow a Wilson line. Their Table~C1\footnote{\url{https://cdsarc.cds.unistra.fr/viz-bin/cat/J/MNRAS/527/521}} lists 1347 systems with multi-epoch Wilson measurements. These systems, hereafter K24/C1, form our \Ktwentyfour{} comparison sample.

We also compare our mass ratios with the orbital results of
\citet[][hereafter Guo25]{Guo2025LAMOSTOrbits} and Gaia DR3
\citep{GaiaCollaboration2023NSS,Gosset2025GaiaSpectro}.
There are 107 systems shared with Guo25 and 13 with Gaia DR3 SB2
solutions. The Gaia comparison uses the systems labelled
\texttt{SB2} in Table~\ref{tab:gaia_class_distribution}.
For Gaia, we calculate the mass ratio from the ratio of the two
published RV semi-amplitudes.

\begin{table}
\centering
\caption{Overlap between the final \MESS{} catalogue and Table~C1 in \Ktwentyfour{}.}

\label{tab:k24_counts}
\begin{tabularx}{\columnwidth}{@{}YV c@{}}
\toprule
\multicolumn{1}{cV}{Catalogue subset} & \multicolumn{1}{c}{Number} \\
\midrule
Final \MESS{} \SBtwo{} systems & 1237 \\
K24/C1 systems in the \MESS{} working sample & 624 \\
Final \MESS{} matched with K24/C1 & 509 \\
Final \MESS{} with no K24/C1 match & 728 \\
\cmidrule(lr){1-2}
K24/C1 in the working sample but not final \MESS{} & 115 \\
\bottomrule
\end{tabularx}
\end{table}

For all three comparisons, we use the same mass-ratio
convention, with the more massive star as component 1.
A catalogue may label the components in the opposite order,
so we convert every positive mass ratio to
\begin{equation}
q_{\rm f}=\min(q,q^{-1})\leq1.
\label{eq:k24_folded_q}
\end{equation}
Where a value is inverted and its uncertainty is available,
we use $\sigma(q_{\rm f})=\sigma(q)/q^2$.
This conversion inverts 12 of the 107 Guo25 mass ratios.
Below, $q$ denotes the mass ratio in this common convention.

\begin{figure}
\centering
\hspace{-5mm}
\includegraphics[width=1.05\columnwidth]{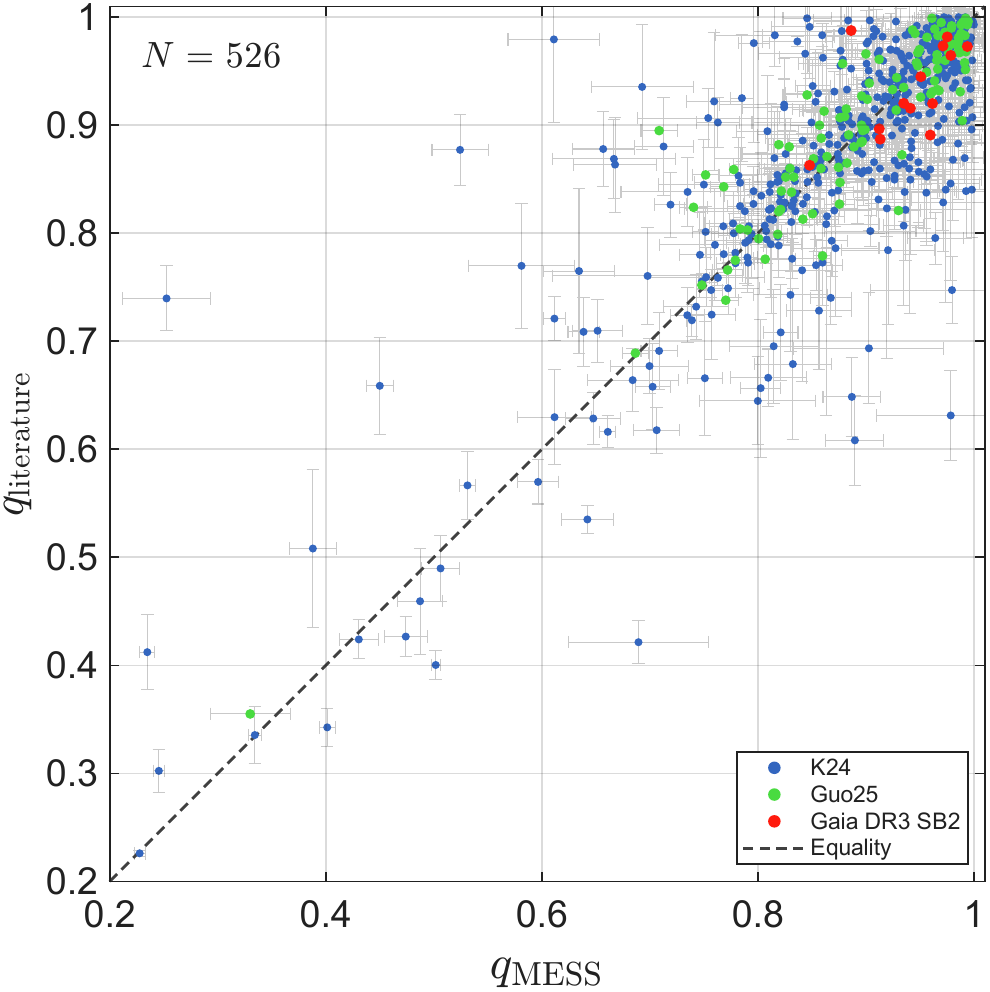}
\caption{Published vs.~\MESS{} mass ratios.
Mass ratios follow the convention of
equation~\eqref{eq:k24_folded_q}.
Grey bars show available $1\sigma$ uncertainties.
$N=526$ is the number of distinct \MESS{} systems, counting systems shared
with more than one comparison catalogue only once.}
\label{fig:k24_q_comparison}
\end{figure}

Figure~\ref{fig:k24_q_comparison} compares the \MESS{} mass
ratios with those from \Ktwentyfour{}, Guo25 and Gaia DR3 SB2
solutions.
We quantify agreement using $n_\sigma$, the absolute
mass-ratio difference divided by the combined $1\sigma$ uncertainty.
Table~\ref{tab:q_comparisons} gives the sample sizes, median
$n_\sigma$ values, and the numbers and percentages of systems with
$n_\sigma<3$.

The mass ratios agree within $3\sigma$ for 480 of 509
\Ktwentyfour{} systems, 95 of 107 Guo25 systems, and all 13 Gaia DR3 \SBtwo{} systems.
Agreement with the orbital results is encouraging, since \MESS{}
derives mass ratios from the Wilson relation without fitting orbits.

\begin{table}
\centering
\caption{Mass-ratio comparisons with \MESS{}.
$n_\sigma=|q_{\rm lit}-q_{\rm MESS}|/\sigma_{\Delta q}$, with
$\sigma_{\Delta q}$ the combined $1\sigma$ uncertainty
(Section~\ref{sec:model_selection}).}
\label{tab:q_comparisons}
\setlength{\tabcolsep}{3pt}
\begin{tabular}{@{}llrcr@{}}
\toprule
Sample & Method & $N$ & \shortstack{Median $n_\sigma$} & $n_\sigma<3$ (\%) \\
\midrule
\Ktwentyfour{} & Wilson & 509 & 0.78 & 480 (94.3) \\
\cmidrule(lr){1-5}
Guo25         & Orbit  & 107 & 1.05 & 95 (88.8) \\
Gaia DR3 SB2  & Orbit  &  13 & 0.53 & 13 (100.0) \\
\bottomrule
\end{tabular}
\end{table}

The \MESSKtwentyfourWorkingNotFinalN{} K24/C1 systems that entered our working
sample but did not reach our catalogue had already passed our screens on
repeated spectra and velocity variability, but were lost later: either
the spectral fit did not converge on a usable two-component solution, or the
solution failed the strict tests of Section~\ref{sec:final_class}. The overlap in Table~\ref{tab:k24_counts} is
best read as a check on the mass ratios themselves rather than as a measure
of how complete either list is.

\section{Luminous giant candidates}
\label{sec:giant_candidates}

Squares in Figure~\ref{fig:gaia_cmd} mark ten systems that have red
colours and lie well above the main sequence on the extinction-corrected CMD;
the same systems are marked in Figure~\ref{fig:alpha_q_t1_t2}. In all ten, the
fitted templates of both components have $\log g\leq3.0$, consistent with
evolved stars. Their mass ratios test whether the two stars could have evolved
independently.

For two coeval stars evolving without binary interaction, both components can
be giants at the same time only if their initial masses are similar. Because
the giant phase is much shorter than the main-sequence lifetime, even a modest
initial mass difference can prevent the two giant phases from overlapping
\citep{KippenhahnWeigertWeiss2012,Hwang2015TwinGiants}.

\begin{figure*}
\centering
\includegraphics[width=\textwidth]{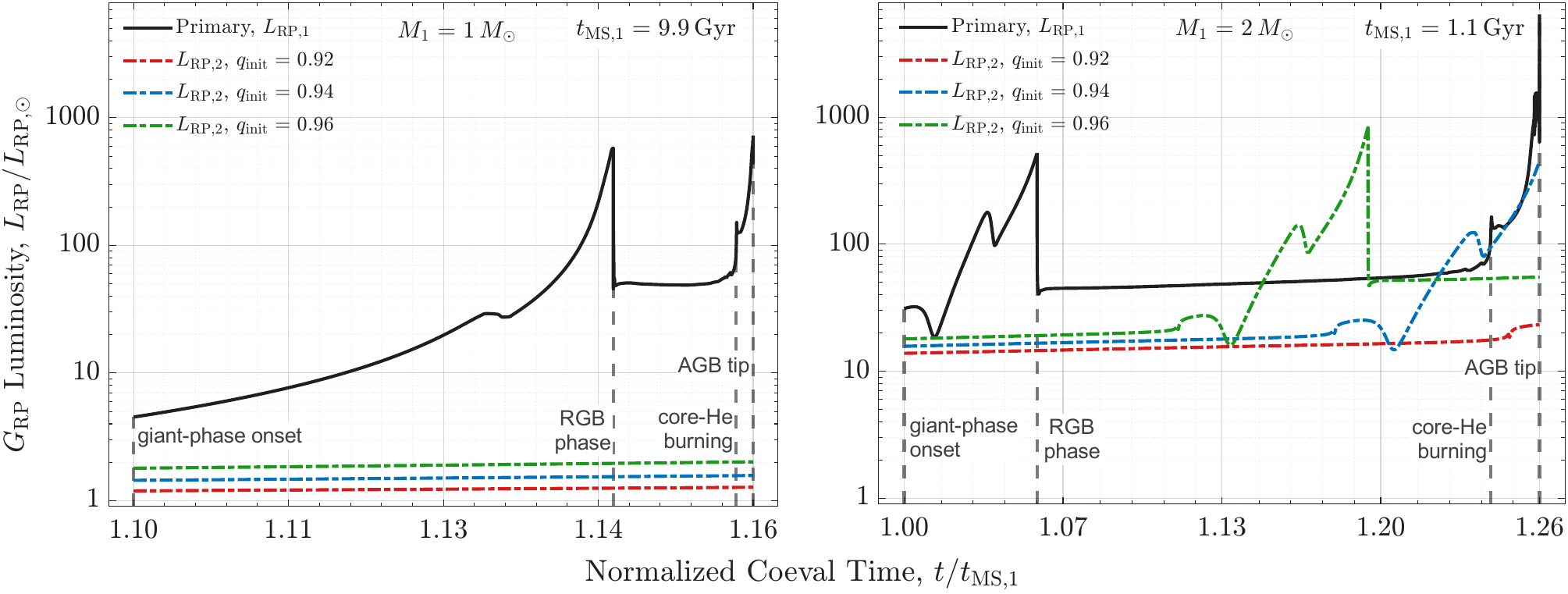}
\caption{\textbf{Gaia $G_{\rm RP}$-band luminosities of coeval MIST pairs.}
Primaries of $1\,\mathrm{M}_{\odot}$ (left) and $2\,\mathrm{M}_{\odot}$
(right) are shown in black; the red, blue and green dash-dotted curves are
secondaries with $q_{\rm init}=0.92$, 0.94 and 0.96. Ages are in units of the primary's main-sequence lifetime, and luminosities are relative to the solar $G_{\rm RP}$ value. Grey dashed lines mark the
primary's giant-phase onset, red-giant branch, core-helium burning and AGB tip.}
\label{fig:giant_phase_fluxes}
\end{figure*}

We tested this with coeval, non-rotating, solar-metallicity MESA Isochrones
and Stellar Tracks (MIST) v1.2 single-star
tracks\footnote{\url{https://mist.science/model_grids.html}}
\citep{Choi2016MIST}, classifying post-main-sequence models with
$\log g\leq3.5$ as giants, i.e. on the red-giant branch (RGB), core-helium
burning or on the asymptotic giant branch (AGB). For primaries of
0.8--5\,$\mathrm{M}_{\odot}$, a simultaneous giant phase requires
$q_{\rm init}\gtrsim0.90$, and often a ratio much closer to unity
(Figure~\ref{fig:giant_phase_fluxes}). These tracks include single-star winds
but no binary interaction.
We therefore do not expect two-giant binary systems with $q\lessapprox0.9$.

Out of the ten giant systems, five present mass ratios significantly (more than
$3\sigma$ below 0.90). The MIST limit applies to the initial mass ratio, whereas
the Wilson result gives the present mass ratio. In evolution without binary
interaction, these two ratios should remain similar. Therefore, if both fitted
components are genuine giants in the ten binaries, independent evolution cannot
explain at least half of them. Their masses must have been changed by
past binary interaction, substantial unequal mass loss or envelope ejection.
Note that in Figure~\ref{fig:alpha_q_t1_t2}, nine of the ten candidates lie on or above the Lucy relation, mostly far above the main-sequence branch, as expected
if their secondaries are giants that lost mass to their companions. The
exception ($q=0.87$, $\alpha\simeq0.32$) may be a giant with a less evolved
companion.

\section{Summary and discussion}
\label{sec:discussion}

We have applied \MESS{} to the medium-resolution red-arm spectra of {LAMOST}
{DR11} \citep{Liu2020MRS,Li2023MRSB} and obtained a catalogue of
\MESSFinalSBtwoN{} double-lined binaries, with \MESSRetainedEpochN{} pairs of
component velocities. The method rests on a single idea: the pairs of measured
RVs lie on a straight line in the plane of the two velocities, whose slope
yields the mass ratio without a period or an orbital solution
\citep{Wilson1941}. A system can therefore be identified as
an \SBtwo{} from a sparse set of observations, such as those the {LAMOST}
survey provides.
The final classification is determined by how closely the velocity pairs follow the Wilson line, rather than relying solely on the spectral-model preference.
Our mass ratios agree within $3\sigma$ with 108 of the 120 published orbital determinations in the comparison samples, indicating that
\MESS{} can obtain mass ratios consistent with orbital results
without fitting orbits.

For each \SBtwo{} system, we release the template pair that best fits the spectra, both component velocities at every used epoch, the mass ratio
$q$, the flux ratio $\alpha$, and the systemic velocity. The flux ratio
$\alpha$ refers to the {LAMOST} red-arm spectral range and is not the ratio
of the stars' total luminosities. The fitted temperatures, surface gravities,
projected rotation speeds and metallicities describe these templates and
should be interpreted with caution as stellar parameters. Noise, line
blending and parameter degeneracies, including those involving projected
rotation speed, can bias their inferred values
\citep{ElBadryRix2018,Traven2020}. Some
contamination may also have survived our checks, since a triple system, a
neighbouring star in the same fibre, or light that varies with time can mimic a
second star \citep{Kovalev2024False,Wang2025Moonlight}.

The \MESS{} analysis presented in
Figure~\ref{fig:alpha_q_t1_t2} shows that most identified \SBtwo{}s lie along a lower branch in the $\alpha$--$q$ plane,  consistent with two main-sequence stars in each binary. However, the figure reveals binaries lying above the main-sequence branch, whose secondaries are brighter than expected for their main-sequence masses. This is expected in contact binaries and Algol-type systems. Contact components share a common envelope and hence similar temperatures, so their flux ratio follows their Roche-lobe sizes rather than their masses. In Algol-type systems, the initially more massive star has transferred mass onto its companion and become the less massive component. Interestingly, the upper branch lies close to the contact-binary relation, $\alpha_{\text{\tiny L}}(q)=q^{0.92}$ \citep{Lucy1968, Webbink2003Contact}.

These interpretations remain
tentative: orbital periods can distinguish between Algol-type systems,
with periods of a few days, and contact binaries, with periods shorter than a
day. The {LAMOST} epochs are usually too sparse to determine such periods, but
photometric light curves from surveys such as Gaia, the Zwicky Transient Facility \citep[ZTF;][]{Bellm2019ZTF} and TESS can provide them. The shape of the light curve can also discriminate in many cases between the two
classes: contact binaries show continuous, nearly sinusoidal variations with
almost equal minima (EW type), whereas Algols show flat maxima and unequal
eclipse depths (EA type). The position of these two types of evolved binaries on the $\alpha$--$q$ plane
can help us constrain their evolutionary paths and the mass transfer they went
through, as has been done for Algols
\citep{NelsonEggleton2001,deMink2007,MennekensVanbeveren2017} and for contact
binaries \citep{YakutEggleton2005,Stepien2006}.

Short-period binaries may pose a problem for our analysis, because each
{LAMOST} epoch is a co-added spectrum whose exposures can span an hour or more.
Over such a span, the RVs of a sub-day binary change appreciably, which smears
the spectral lines and biases the measured line widths and RV amplitudes.
Since smearing averages the velocities of both components over the same time
interval, the averaged RVs still lie on the Wilson line, so the derived $q$ should be affected only to second order, through distortions of the line profiles. We therefore list in Table~\ref{tab:epoch_catalog_example} the exposure span of each epoch, so readers can identify observations that span a
substantial fraction of an orbital period, where smearing may be important. A detailed study of the contact-binary candidates and of the effects of co-adding will be presented in Paper~II of this series (Nachmani, Mazeh \& Faigler, in preparation).

Large samples of \SBtwo{}s should allow us to study the mass-ratio distribution of binaries and its dependence on stellar mass, temperature, metallicity, and orbital eccentricity. These relationships provide important tests of theories of binary formation and evolution
\citep{Bate2012,DucheneKraus2013,MoeDiStefano2017,MoeKratterBadenes2019}. The
measured mass- and flux-ratio distributions, however, reflect observational
biases: an \SBtwo{} is easier to detect when both stars contribute clear
spectral lines, which favours pairs of similar brightness and often of similar
mass \citep{Halbwachs2003,Mazeh2003Infrared,Goldberg2003,MoeDiStefano2017}. Any
population study based on this catalogue must therefore account for these biases.

The ten luminous candidates of Section~\ref{sec:giant_candidates} deserve
particular attention. Both their combined Gaia CMD positions and low-gravity
{LAMOST} template fits indicate evolved stars, but this evidence does not establish that both components are giants. Half have present-day mass ratios more than $3\sigma$ below $q_{\rm init}\simeq0.90$, the
approximate lower limit we found in Section~\ref{sec:giant_candidates} for
coeval, non-interacting MIST tracks \citep{Choi2016MIST}. Well-studied detached
double-giant binaries have nearly equal masses
\citep{Rawls2016DoubleRedGiant,Beck2018DoubleRedGiant}, whereas the interacting
system J050248.40+500610.6 has $q\approx0.13$
\citep{Kovalev2026DoubleGiant}. If both fitted components in our candidates
are genuine giants in the same binary, their low mass ratios would therefore
point to past binary interaction, unequal mass loss or envelope ejection
\citep{Crawford1955Algol,Paczynski1971,DeMarcoIzzard2017,
Li2022PostMassTransfer}.

Because no orbit is required for our analysis, the catalogue spans a wide range of
sampling, from systems with enough epochs for a period search to systems still
observed too sparsely for one. Searching for periods and fitting orbits is the
natural next step wherever the sampling allows it, since the orbital solution of
an \SBtwo{} system yields two minimum masses. Where the inclination is also
known, from eclipses or from an astrometric orbit, those become the two
individual masses \citep{Pourbaix2004,Torres2010,Serenelli2021Masses,GaiaCollaboration2023NSS}.

Two of our selection thresholds were set pragmatically rather than derived: the
requirement of at least ten observations per target, and the empirical
RV-scatter boundary of Figure~\ref{fig:rv_selection}. Relaxing either would
admit more targets while making the sample less reliable and its selection
function harder to characterize \citep{Rix2021SelectionFunctions}; where that
trade-off turns unfavourable is worth testing.

The catalogue in its current form can also be searched for tertiary companions. Close spectroscopic binaries often have a third star \citep{Tokovinin2006Tertiaries,MoeDiStefano2017}. A third
body in a wider orbit shifts the centre of mass of the inner pair, moving both
component velocities together and displacing the intercept of the Wilson line
without changing its slope. The signature is therefore a residual trend in time
that is shared by the two components. The median baseline of $\sim 1200$~d
sets the scale: tertiaries with much longer periods would produce a drift too
slow to separate from the fit. Such longer-period companions may be revealed by {Gaia} {DR4},\footnote{{Gaia} {DR4} is planned for 2 December 2026 and will include the epoch astrometry of all sources; see \url{https://www.cosmos.esa.int/web/gaia/dr4}.} through astrometric orbits, common proper-motion or resolved wide companions. In the next phase of the analysis we plan to search for such tertiaries, to analyse the {LAMOST} blue arm, and to combine our RVs with those released by {Gaia} {DR4}. More broadly, combined with Gaia parallaxes and proper motions, our systemic velocities give the space motions of the systems, so the sample can also show how the binary population varies with position in the Galaxy, such as height above the disc, and with Galactic kinematics.

We plan to apply \MESS{} to other large sets of observed spectra, such as those
obtained by the RVS on board {Gaia}
\citep{Katz2023}. {Gaia} {DR3} published 5376 \SBtwo{} and \SBtwo{}C orbital solutions
\citep{GaiaCollaboration2023NSS,ElBadry2024GaiaReview}. These came from a
separate double-lined branch of the spectroscopic-orbit processing, whose SB1
chain is described by \citet{Gosset2025GaiaSpectro}. {DR4} is expected to deliver
about 6.91 billion individual-epoch RVS spectra,\footnote{These are expected product sizes and may still change. See
\url{https://www.cosmos.esa.int/web/gaia/dr4}.} while a preliminary Gaia Data Processing and Analysis Consortium (DPAC) forecast expects about 7000 stand-alone SB2 solutions.\footnote{F. Arenou,
``Stellar multiplicity with Gaia DR4,'' EAS Annual Meeting 2026:
\url{https://doi.org/10.5281/zenodo.21156748}.} Thus, only a small fraction of
the sources with repeated RVS spectra are expected to receive stand-alone \SBtwo{}
orbital solutions. \MESS{}, which requires the velocity pairs but not the period, might identify more binaries with derived mass and flux ratios.

\section*{Acknowledgements}
We thank the referee, Mikhail Kovalev, for his constructive comments, which have helped us improve both the content and the presentation of the paper.

We also thank the teams that build and operate the facilities and archives used in this study. The Guoshoujing Telescope (LAMOST) is a National Major Scientific Project
built by the Chinese Academy of Sciences, funded by the National Development
and Reform Commission, and operated and managed by the National Astronomical
Observatories, Chinese Academy of Sciences.

This work has made use of data from the European Space Agency (ESA) mission
{\it Gaia},\footnote{\url{https://www.cosmos.esa.int/gaia}} processed by the
{\it Gaia} Data Processing and Analysis Consortium (DPAC).\footnote{
\url{https://www.cosmos.esa.int/web/gaia/dpac/consortium}} Funding for the
DPAC has been provided by national institutions, in particular the
institutions participating in the {\it Gaia} Multilateral Agreement.

\section*{Data availability}
The four machine-readable catalogue products and their validation and cross-match summaries will be made available as online supplementary material with the published article. The underlying LAMOST, Gaia and TESS survey products are available through their respective public archives.

\bibliographystyle{mnras}
\bibliography{references_messII_v28}

\appendix
\section{Catalogue-defining equations and decision rules}
\label{app:selection_equations}

This appendix collects the exact equations behind the concise descriptions in
Sections~\ref{sec:data_preparation} and \ref{sec:raw_mess}. Threshold
inequalities retain the strict or inclusive sense used by the analysis.

\subsection{Agreement between repeated spectra and RV pre-selection}
\label{app:preselection_equations}

For arm $X$, let $\mathcal G_X$ contain epochs with usable normalized spectra, and let $\mathcal P_{m,X}\subset\mathcal G_X\setminus\{m\}$ contain the epochs whose pairwise correlation with epoch $m$ is finite. The spectrum-agreement score is
\begin{equation}
\mathcal C_{m,X}=
\frac{1}{|\mathcal P_{m,X}|}
\sum_{n\in\mathcal P_{m,X}}
\max_s\rho(f_{m,X},f_{n,X};s),
\label{eq:epoch_consistency}
\end{equation}
where $\rho$ is the normalized one-dimensional cross-correlation and $s$ is the velocity-lag index. For the finite red-arm scores, we define the mean absolute deviation about the mean, $D_{\mathrm{mean}}$, and an associated scaling factor $X_R$:
\begin{equation}
\begin{aligned}
D_{\mathrm{mean}}(\mathcal C_R)
  &=\frac{1}{N_C}\sum_{j=1}^{N_C}
    \left|\mathcal C_{j,R}-\overline{\mathcal C}_R\right|,\\
X_R&=\max\!\left[0.01,\,
    1.2534D_{\mathrm{mean}}(\mathcal C_R)\right].
\end{aligned}
\label{eq:epoch_consistency_scale}
\end{equation}
Epoch $m$ passes this consistency filter when its score satisfies:
\begin{equation}
\mathcal C_{m,R}\geq
\max\!\left(0.8\widetilde{\mathcal C}_R,\,
\widetilde{\mathcal C}_R-10X_R\right),
\label{eq:epoch_consistency_filter}
\end{equation}
where $\widetilde{\mathcal C}_R$ is the median finite score.

The RV statistic uses a different deviation estimator:
\begin{equation}
\sigma_{\mathrm{RV},R}
=1.48\,\operatorname{med}_m
\left|\mathrm{RV}_{m,R}-\operatorname{med}_n(\mathrm{RV}_{n,R})\right|.
\label{eq:rv_scatter}
\end{equation}
After the joint consistency and \(\mathrm{SNR}\geq20\) epoch screen, a system
enters the working sample only when
\begin{equation}
\sigma_{\mathrm{RV},R}>
A_R\,\widetilde{\mathrm{SNR}}^{\,m_R},
\label{eq:rv_variability_cut}
\end{equation}
with the boundary fixed by the two adopted anchors:
\begin{equation}
\begin{aligned}
m_R&=\frac{\ln(2/10)}{\ln(200/15)}\simeq-0.62,\\
A_R&=\frac{10\,\kms}{15^{m_R}}\simeq53.8\,\kms.
\end{aligned}
\label{eq:rv_variability_coefficients}
\end{equation}

\subsection{Wilson fit, outliers and uncertainties}
\label{app:wilson_equations}

Writing equation~\eqref{eq:wilson_relation}
in standard form, with the mass ratio $q$ and systemic velocity $\gamma$ as the
fit parameters, gives
\begin{equation}
\mathrm{v}_{1,m} + q\mathrm{v}_{2,m} = \gamma(1+q).
\label{eq:wilson_standard_form}
\end{equation}
When the two component RV errors are
uncorrelated, the variance of the numerator below is
$\sigma_{1,m}^2+q^2\sigma_{2,m}^2$. The fit therefore minimizes

\begin{equation}
\begin{aligned}
\chi^2(q,\gamma)
  &=\sum_m
    \frac{(\mathrm{v}_{1,m} + q\mathrm{v}_{2,m} - \gamma(1+q))^2}
    {\sigma_{1,m}^2+q^2\sigma_{2,m}^2},\\
\nu&=N-2,
\end{aligned}
\label{eq:wilson_objective}
\end{equation}
where $N$ is the number of velocity pairs in the fit ($N_t$ before outlier rejection, $N_u$ after).
For observation $m$, the signed perpendicular residual from the fitted Wilson line is calculated using the standard orthogonal distance formula:
\begin{equation}
r_{\perp,m} = \frac{\mathrm{v}_{1,m} + q\mathrm{v}_{2,m} - \gamma(1+q)}{\sqrt{q^2 + 1}}.
\label{eq:wilson_perpendicular_residual}
\end{equation}
Because it is normalized by the geometric factor $\sqrt{q^2 + 1}$, $r_{\perp,m}$ has units of velocity and is the shortest signed distance from the measured velocity pair to the line in the two-velocity plane. The Wilson residual panels plot $r_{\perp,m}$ on the vertical axis and observing time on the horizontal axis.

Define $\sigma_{\min}\equiv0.01\,\kms$ as the minimum RV
uncertainty and $\sigma_{\rm cal}\equiv1\,\kms$ as the approximate
allowance for calibration scatter described in
Section~\ref{sec:postprocessing}. Recognized non-informative error sentinels are replaced
by the median finite, positive, non-sentinel error of the same system. The base
errors are then
\begin{equation}
\sigma_{i,m}^{(0)}=
\max\!\left[\sigma_{\min},\,
\sqrt{\sigma_{i,m,\mathrm{rep}}^2+\sigma_{\rm cal}^2}\right].
\label{eq:base_errors}
\end{equation}
To remove outliers robustly without excessive refitting, we follow a selective leave-one-out procedure. We allow a maximum of $N_{\rm out}=\operatorname{round}(0.1N_t)$ points to be rejected. First, we calculate the perpendicular distance from every point to a provisional line fitted to all points, dividing this distance by the expected uncertainty to obtain a standardized residual. We isolate a subset of the points with the largest residuals to examine further. For each examined point, we refit the Wilson line without it and calculate its ``leave-one-out'' standardized score relative to this new line.

At most $N_{\rm out}$ points with a leave-one-out score $>4$ are removed. As a final check, any removed point is restored if its score against the newly finalized relation drops to $\leq4$.

After this, every used RV
uncertainty and both formal uncertainties, $\sigma_q$ and $\sigma_\gamma$, are
multiplied by
\begin{equation}
s=\max\!\left[
\sqrt{\max(\chi_\nu^2,\epsilon)},\,
\frac{\sigma_{\min}}{\min_{i,m}\sigma_{i,m}^{(0)}}
\right],
\label{eq:error_scale}
\end{equation}
where \(\chi_\nu^2\) is evaluated before scaling and \(\epsilon\) is machine
precision. The factor may inflate or deflate the errors, but the final floor
remains $\sigma_{\min}$.

Let $\mathcal U$ denote the used observation pairs, let $N_u=|\mathcal U|$, and let $i=1,2$ label the two components. We define
\begin{subequations}
\label{eq:amplitude_metrics}
\begin{equation}
\bar{v}_i=
\frac{1}{N_u}\sum_{m\in\mathcal U}v_{i,m},
\end{equation}
\begin{equation}
K_{i,\mathrm{est}}=
\frac{\sqrt{2}\sqrt{\pi/2}}{N_u}
\sum_{m\in\mathcal U}
\left|v_{i,m}-\bar{v}_i\right|,
\end{equation}
\begin{equation}
\sigma_{i,\mathrm{med}}=
\operatorname{median}_{m\in\mathcal U}
\left(\sigma_{i,m}\right),
\end{equation}
\begin{equation}
\sigma(K_{i,\mathrm{est}})
\equiv
\frac{\sigma_{i,\mathrm{med}}}{\sqrt{N_u}},
\end{equation}
\begin{equation}
\frac{K_{i,\mathrm{est}}}{\sigma(K_{i,\mathrm{est}})} =
\frac{K_{i,\mathrm{est}}\sqrt{N_u}}
{\sigma_{i,\mathrm{med}}}.
\end{equation}
\end{subequations}
Here $K_{i,\mathrm{est}}$ is an effective estimate of the velocity amplitude. Each velocity sequence is centred on its mean over the used observations, so this calculation does not use the systemic velocity $\gamma$ from the Wilson fit. If many observations are distributed evenly over the orbit, $\bar{v}_i$ approaches $\gamma$; with few or unevenly spaced observations, the two values can differ. The factor $\sqrt{\pi/2}$ converts the mean absolute deviation of a Gaussian distribution to a standard-deviation-like scale, and the factor $\sqrt{2}$ converts the root-mean-square value of a uniformly sampled circular velocity curve to its semi-amplitude. Therefore, $K_{i,\mathrm{est}}$ is an effective velocity scale rather than an unbiased orbital semi-amplitude. For a circular orbit sampled uniformly in time,
\begin{equation}
K_{i,\mathrm{est}}
\longrightarrow
\frac{2}{\sqrt{\pi}}K_i
\simeq1.128K_i.
\end{equation}
The quantity $\sigma(K_{i,\mathrm{est}})$ is the uncertainty scale adopted for the catalogue-selection test. It uses the median final RV uncertainty and decreases as $N_u^{-1/2}$. It is not a formal uncertainty obtained from a fitted orbit and does not include incomplete orbital coverage or systematic errors in the templates. The ratio $K_{i,\mathrm{est}}/\sigma(K_{i,\mathrm{est}})$ should therefore be read as a selection diagnostic, not as the formal significance of an orbital semi-amplitude.

\subsection{Final \SBtwo{} gate}
\label{app:classification_gate}
Let $\sigma(q)$ denote the final scaled formal uncertainty in $q$, and let
$V_{\rm max}=1000\,\kms$ be the maximum radial velocity searched by \MESS{}. Define
\begin{equation}
N_{\rm edge}=
\sum_{i=1}^{2}\sum_m
\mathbf{1}\!\left(|\mathrm{v}_{i,m}|>0.99\,V_{\rm max}\right),
\label{eq:extreme_count}
\end{equation}
the number of component velocities lying within one per cent of the search
boundary, where the count is made before Wilson-outlier removal. Every final
\SBtwo{} must first satisfy
\begin{equation}
0.02\leq q\leq1,
\qquad
\frac{q}{\sigma(q)}>3,
\qquad
N_{\rm edge}<2.
\label{eq:common_gate}
\end{equation}
Let $c$ denote the class selected by the minimum BIC. The effective-amplitude requirement is
\begin{equation}
\begin{aligned}
c\in\{\Sone,\SBone\}:&\quad
\frac{K_{1,\mathrm{est}}}{\sigma(K_{1,\mathrm{est}})}>20
\quad\text{and}\quad
\frac{K_{2,\mathrm{est}}}{\sigma(K_{2,\mathrm{est}})}>20,\\
c=\SBtwo:&\quad
\frac{K_{1,\mathrm{est}}}{\sigma(K_{1,\mathrm{est}})}>20
\quad\text{or}\quad
\frac{K_{2,\mathrm{est}}}{\sigma(K_{2,\mathrm{est}})}>20.
\end{aligned}
\label{eq:class_components}
\end{equation}
In addition, the system must satisfy
\begin{equation}
\frac{q}{\sigma(q)}>10
\quad\text{or}\quad
\chi_\nu^2<
\begin{cases}
3, & c=\Sone,\\
10, & c\in\{\SBone,\SBtwo\}.
\end{cases}
\label{eq:class_gate}
\end{equation}
The limits at 20, 3 and 10 are strict. The condition $q/\sigma(q)>10$ may replace only the class-dependent $\chi_\nu^2$ limit. It cannot replace the effective-amplitude requirement or any of the common requirements in equation~\eqref{eq:common_gate}.

\subsection{Wilson-line coverage}
\label{app:coverage_gate}

For the used points, define a coordinate
along the fitted line and the relative size of its largest gap, $G$:
\begin{equation}
\begin{aligned}
t_m &= \frac{-q\mathrm{v}_{1,m} + \mathrm{v}_{2,m}}{\sqrt{1+q^2}},\\
G &= \frac{\max_j(t_{j+1}-t_j)}
{\max_m t_m-\min_m t_m},
\end{aligned}
\label{eq:gap_metric}
\end{equation}
where the values of $t_m$ are sorted in the second expression. The side test is applied only after the full-system gate passes and only when $G>0.50$. At least one side must satisfy
\begin{equation}
\begin{gathered}
N_{\rm side}\geq3,\qquad
T_{\rm side}\equiv
\frac{\chi^2_{\rm fixed,side}}{N_{\rm side}-2}<10,\\
|q_{\rm side}-q|\leq3\sigma(q),\qquad
q_{\rm side}>0,\qquad
\frac{q_{\rm side}}{\sigma(q_{\rm side})}>3.
\end{gathered}
\label{eq:side_gate}
\end{equation}
$T_{\rm side}$ measures how well one side of the gap agrees with the Wilson
line fitted to the complete system: its numerator is the $\chi^2$ of those
points about that fixed line, evaluated with the unscaled base errors of
equation~\eqref{eq:base_errors}, and its denominator is
$N_{\rm side}-2$, the degrees of freedom of the independent
two-parameter Wilson fit to that side. That fit, which supplies
$q_{\rm side}$ and $\sigma(q_{\rm side})$, is folded to
$q_{\rm side}\leq1$ where necessary but receives no outlier pass, error
rescaling, amplitude gate or recursive gap test.

If neither side passes equation~\eqref{eq:side_gate}, the \SBtwo{} classification is rejected: the system is reassigned to \Sone{} when either side holds a single observation, and to \SBone{} otherwise.

\end{document}